\documentclass[11pt]{article}

\usepackage{graphicx}
\usepackage[margin=1in]{geometry}
\usepackage[utf8]{inputenc}
\usepackage{algorithm}
\usepackage{algorithmicx}
\usepackage[noend]{algpseudocode}
\usepackage[noadjust]{cite}
\usepackage{amsthm}
\usepackage{mathtools}
\usepackage{amssymb}
\usepackage{amsmath}
\usepackage{amsfonts}
\usepackage{todonotes}
\usepackage{authblk}
\usepackage{rotating}
\usepackage{xspace}
\usepackage[shortlabels]{enumitem}
\usepackage{verbatim}
\usepackage{mathrsfs}
\usepackage{framed}
\usepackage{thm-restate}
\usepackage[capitalise]{cleveref}
\crefname{algorithm}{Algorithm}{Algorithms}
\crefname{equation}{Equation}{Equations}
\usepackage{colortbl}
\usepackage{array,multirow}
\usepackage[most]{tcolorbox}
\usepackage{tikz}
\usepackage{forest}
\usepackage{subcaption}
\usetikzlibrary{arrows.meta,decorations.pathreplacing,calc,hobby}
\usetikzlibrary{decorations.pathmorphing}
\usetikzlibrary{shapes.geometric, calc, positioning}

\algnewcommand{\LeftComment}[1]{\Statex \(\triangleright\) #1}

\newfloat{datastructure}{htbp}{loa}
\floatname{datastructure}{Data Structure}
\newfloat{procedures}{htbp}{loa}
\floatname{procedures}{Helper Procedures}

\crefname{algorithm}{Algorithm}{Algorithms}
\Crefname{algorithm}{Algorithm}{Algorithms}
\crefname{datastructure}{Data Structure}{Data Structures}
\Crefname{datastructure}{Data Structure}{Data Structures}
\crefname{procedures}{Helper Procedure}{Helper Procedures}
\Crefname{procedures}{Helper Procedure}{Helper Procedures}

\def\dd{\mathinner{.\,.}}
\newcommand{\cO}{\mathcal{O}}
\newcommand{\Oh}{\cO}

\newcommand{\occ}{\ensuremath{\mathit{occ}}}
\newcommand{\rev}{\mathrm{rev}}

\newcommand{\first}{\ensuremath{\mathsf{first}}}

\newcommand{\last}{\ensuremath{\mathsf{last}}}

\newcommand{\Pos}{\ensuremath{\mathsf{Pos}}}
\newcommand{\lab}{\ensuremath{\mathsf{lab}}}
\newcommand{\onext}{\ensuremath{\mathsf{next^\odot}}}

\newcommand{\anextl}{\ensuremath{\mathsf{next^\ast_{left}}}}
\newcommand{\anextr}{\ensuremath{\mathsf{next^\ast_{right}}}}

\newcommand{\follow}{\ensuremath{\mathsf{follow}}}
\newcommand{\Aut}{\ensuremath{\mathcal{A}}}
\newcommand{\Lay}{\ensuremath{\mathcal{G}}}

\DeclareMathOperator{\lca}{lca}
\DeclareMathOperator{\depth}{depth}
\DeclareMathOperator{\lchild}{left}
\DeclareMathOperator{\rchild}{right}
\DeclareMathOperator{\parent}{parent}
\DeclareMathOperator{\lext}{lastextent}
\DeclareMathOperator{\fext}{firstextent}
\DeclareMathOperator{\lsum}{leftsum}
\DeclareMathOperator{\rsum}{rightsum}
\DeclareMathOperator{\summ}{sum}

\newcommand{\Li}{\ensuremath{i_l}}
\newcommand{\Ri}{\ensuremath{i_r}}

\newcommand{\lChild}{\ensuremath{Child_l}}
\newcommand{\rChild}{\ensuremath{Child_r}}

\newcommand{\flagbit}{\ensuremath{flag}}

\newtheorem{theorem}{Theorem}[section]
\newtheorem{lemma}[theorem]{Lemma}

\newtheorem{claim}{Claim}
\newtheorem{corollary}[theorem]{Corollary}
\theoremstyle{definition}
\newtheorem{definition}[theorem]{Definition}

\newtcolorbox{problemBox}[1]{%
  colback=gray!5!white,
  colbacktitle=gray!5!white,
  colframe=gray!50!black,
  title=#1,
  fonttitle=\bfseries,
  boxrule=0.5pt,
  top=1mm,
  bottom=1mm,
  left=1mm,
  right=1mm,
  enhanced,
}

\title{Trade-Offs for Enumerating Regular Expression Parsings}
\author[1]{Philip Bille}
\author[2]{Paweł Gawrychowski}
\author[2]{Adam Górkiewicz}
\author[1]{Inge Li Gørtz}
\author[2]{Pola Marciniak}
\affil[1]{Technical University of Denmark} 
\affil[2]{University of Wrocław}

\date{}

\begin{document}

\maketitle

\begin{abstract}
Given a regular expression $R$ of size $m$ and a string $Q$ of length $n$, it is a textbook exercise that we can check if $Q\in L(R)$ in
$\Oh(nm)$ time and $\Oh(n+m)$ space, and with the recent fine-grained complexity results we know that
one shouldn't expect a much faster algorithm. A witness of $Q\in L(R)$, namely the corresponding parsing, can
be trivially found in $\Oh(nm)$ time and space by storing the whole dynamic programming table and tracing back the corresponding path.
Such space complexity might be prohibitively large, but
a more complicated reasoning allows for finding a parsing in the same time and space complexity as checking if $Q\in L(R)$.
We consider enumerating all parsings, for a given $R$ and $Q$ such that $Q\in L(R)$.
This can be seen as an extreme case of enumerating all results
of a regular document spanner.
While there are time-efficient algorithms for enumerating all results of a regular document spanner
(under some assumptions), all of them start with explicitly constructing the product of
the automaton and the string, resulting in space complexity $\Omega(nm)$, which
might be prohibitive.
Our main result is a smooth time-space tradeoff:
for any parameter $\tau \leq m$, there is an algorithm that uses only $\Oh(n\tau + m)$ space and,
after an initial $\Oh(nm)$ preprocessing, outputs each parsing in amortised $\Oh(nm/\tau)$ time.
\end{abstract}

\section{Introduction}

Enumeration is a standard paradigm in databases and information retrieval when the set of answers to a given problem is much larger than the input. An enumeration algorithm preprocesses the input into a compact representation that we can subsequently use to output the answers one by one. The goal is to optimise the preprocessing time, the delay between outputs, and the space used by the representation and the enumeration. Modern enumeration algorithms date back to the 1970s and have been studied for a wide range of combinatorial problems, see e.g., the surveys~\cite{Strozecki2019Enumeration, wasa2016enumeration,strozecki2023enumeration,segoufin2014glimpse}. 


In this paper, we consider enumeration algorithms for parsing regular expressions in a document. A regular expression $R$ specifies a set of strings formed by characters from an alphabet $\Sigma$ combined with concatenation ($\odot$), union ($\mid$), and Kleene star ($^\ast$) operators. For instance, $(a|b\odot a)^\ast$ describes the set of strings of $a$s and $b$s such that every $b$ is followed by an $a$. Given a regular expression $R$ and a string $Q$, we say that $Q$ \emph{matches} $R$ if $Q$ is one of the strings specified by $R$. If $Q$ matches $R$, a \emph{parsing} of $Q$ with $R$ is a mapping of each character in $Q$ to a character in $R$ corresponding to the match. For instance, if $R = (a|a\odot b|b\odot a)^\ast$ and $Q = aba$, then $Q$ matches $R$ and examples of parsings of $Q$ with $R$ are $1,4,5$ and $2,3,5$. Given $R$ and $Q$, the \emph{regular expression parsing enumeration problem} is to enumerate all parsings of $Q$ with $R$.

Enumerating regular expression parsing is a useful primitive whenever deciding membership is insufficient, and different explanations of a match must be inspected. For instance, in textual information retrieval applications, different parsings may represent distinct interpretations of the same input regular expression, and we can recover these by enumerating them. 

\paragraph{Document spanners.}
The \emph{document spanners} framework considers a different type of enumeration for regular expressions. Here, the goal is to efficiently enumerate all substrings (called \emph{spans}) of a string that matches a specified pattern, see, e.g.,~\cite{fagin2015document, maturana2018document, freydenberger2018joining, amarilli2021constant,  10.14778/3611479.3611488}.
A regular document spanner can be defined by a variable-set automaton: an NFA
extended with capture variables to extract spans. The transitions
can open and close each variable $x$ to extract substrings of the string. Each variable should
be opened and then closed (and then cannot be opened again). Then, the output of such
a regular document spanner is a sequence of spans corresponding to the substrings extracted
by the variables. 
Enumerating regular expression parsing can be expressed within this framework, if one
removes the assumption that each variable is opened and closed once (otherwise, we cannot handle
Kleene stars), which doesn't seem to have been done in the literature (but might be doable).
More importantly, the algorithmic results on regular document spanners seem to often assume
that the size of the regular expression (or the automaton) is constant, that is, they mostly
focus on the \emph{data complexity} perspective. In particular, they start with constructing the product
of the automaton and the string, which incurs space complexity $\Omega(nm)$.
A high-level motivation for our work is to begin a systematic attempt at designing algorithms
for regular document spanners (and related problems) that are not only time-efficient but
only space-efficient when considering the \emph{combined complexity}. Thus, we would like to see if, at least for enumerating regular expression parsing,
which can be seen as an extreme case of enumerating outputs of a regular document spanner,
we can design a time-efficient algorithm that uses $o(nm)$ space.

\paragraph{Known results.}
While regular expression matching has been extensively studied from the algorithmic point of view,
enumerating regular expression parsing doesn't seem to have been explicitly considered in the literature.
However, we can combine standard techniques and well-known algorithms to derive a simple solution to the problem as follows. Let $n$ be the length of $Q$ and $m$ be the size of $R$. We first use Thompson's textbook algorithm~\cite{Thompson1968} to construct and simulate a non-deterministic finite automaton (NFA). This produces a sequence of state-sets $S_0, \ldots, S_n$ such that $S_i$ is the set of states reachable from the starting state via a path that matches the length-$i$ prefix of $Q$. In particular, we can determine if $Q$ matches $R$ (without enumerating the parsings) by determining if the accepting state appears in $S_n$. The NFA has $\Oh(m)$ states and transitions, and each position in $R$ has its corresponding state in the NFA. We construct and store each of the $n+1$ state-sets in $\Oh(nm)$ total time and space. Next, we construct a layered DAG with $n+1$ layers that encodes all parsings. The $i$-th layer consists of the positions in $R$ corresponding to the $i$-th state-set and there is an edge from a position $p$ in layer $i$ to a position $q$ in layer $i+1$ if there is a path from $p$ to $q$ matching $Q[i+1]$ in the NFA. The DAG has $\Oh(nm)$ vertices and $\Oh(nm^2)$ edges. We remove vertices that cannot reach a vertex in the last layer corresponding to an accepting state, and perform a depth-first traversal to enumerate all source-to-sink paths~\cite{TR1975}. It is straightforward to see that these paths correspond precisely to the parsing of $Q$ in $R$. In total, this algorithm uses $\Oh(nm^2)$ preprocessing time and space, and outputs each parsing in $\Oh(n)$ time. Thus, we can enumerate all $\occ$ parsings in $\Oh(nm^{2}+\occ \cdot n)$ time using $\Oh(nm^{2})$ space.
	
	
\paragraph{Our results.} We significantly improve on the simple solution sketched above by designing an algorithm with a parameter $\tau \leq m$ that controls the trade-off between the time per parsings and the preprocessing space. Namely, we show the following theorem.

\begin{restatable}{theorem}{Amortised}
\label{thm: Amortised}
Given a regular expression $R$ of size $m$, a string $Q$ of length $n$, and a parameter $\tau \leq m$, there exists an algorithm that 
uses $\Oh(n\tau + m)$ space and, after an initial $\Oh(nm)$ preprocessing, outputs each parsing in amortised $\Oh(nm/\tau)$ time.
\end{restatable}

In particular, we can enumerate all $\occ$ parsings in $\Oh(nm  + \occ\cdot nm/\tau)$ time and $\Oh(n\tau + m)$ space. 
More generally, for every $\occ'=1,\dots,\occ$, our algorithm outputs the first $\occ'$ parsings in $\Oh(nm  + \occ'\cdot nm/\tau)$ time and $\Oh(n\tau + m)$ space.


\paragraph{Techniques.}
As described above, we can use Thomson's textbook algorithm~\cite{Thompson1968} to construct in $\Oh(nm^{2})$ time and space a DAG in which the source-to-sink paths are in one-to-one correspondence with the parsings. Another simple approach is to avoid computing the whole DAG and instead finding the parsing recursively. We start from the vertex corresponding to the starting state in layer 0. In every step of the recursion, we extract and store the at most $\Oh(m)$ edges outgoing from the current state labelled with the next character $Q[i]$ and then recurse on each of them separately, adding the corresponding character to the current parsing. Since each recursive call stores at most $\Oh(m)$ states and the depth of the recursion is bounded by $n$ the total space is $\Oh(nm)$. To make sure that the total running time is related to the number of parsings, we precompute, for every layer $i$ and state $p$, whether the remaining suffix of $Q[i..n]$ can be accepted starting from $p$. Such information can be preprocessed in $\Oh(nm)$ time and space, and allows us to avoid exploring edges that do not lead to generating at least one parsing.
The resulting algorithm works in $\Oh(nm)$ time per parsing. To improve on this, we show how to extract the outgoing edges in output-sensitive time complexity. That is, for every $i$ we build a separate data structure of size $\Oh(m)$, called the \emph{pruned transition oracle} and denoted $\mathcal{D}_{i}$, such that given a state $p$ we can query $\mathcal{D}_{i}$ to obtain the edges outgoing from $p$ labelled with $Q[i]$ leading to states that can reach an accepting state in the last layer. The transition oracle is a simplification of the data structure of Bille and G{\o}rtz~\cite{DBLP:conf/soda/BilleG24} that avoids any extra doubly-logarithmic factor in the query complexity. This leads to $\Oh(nm)$ time and space preprocessing and produces each parsing in $\Oh(n)$ time.

Our next step is designing an algorithm using $\Oh(m + n)$ space and $\Oh(nm)$ time per parsing. The algorithm is based on a divide-and-conquer strategy applied to the layers of the graph. We first compute the states of the middle layer $M$ of the graph. Each path must cross the middle layer in exactly one state $p$ in layer $M$. Consequently, each such path can be decomposed into two independent paths intersecting at $p$: a prefix path from the initial state to $p$ labelled with $Q[1..M]$ and a suffix path from $p$ to an accepting state labelled with $Q[M+1..n]$. The set of all accepting paths is exactly the Cartesian product of these prefix and suffix path sets.  We simulate a double nested loop over the prefix and suffix paths for each middle state $p$ recursively generating the paths in both sets. The recursion repeats the process of finding a middle state and splitting their paths.
A crucial observation is that, once only a single path remains, we can revert to the known algorithm that recovers a single parsing in $\Oh(nm)$ time and $\Oh(n+m)$ space~\cite{DBLP:journals/acta/BilleG22} (which needs to be slightly generalised). To detect when to do so, we need to design a counting procedure which, given a threshold parameter $\tau$ and two states, returns the number of paths between the given states if it does not exceed $\tau$.
Carefully choosing whether we should first iterate over the prefix or the suffix paths allows us to ensure that the total time is $\Oh(\occ \cdot nm)$.

The trade-off algorithm further builds on this idea. With the larger space budget we can allow to precompute more information. For example, when a state $p$ in the layer $M$ has at most $\tau$ prefix or suffix paths then we can compute and store all of them instead of recomputing them recursively. This allows us to avoid recursing on both sides for such states, and intuitively recursing only on one side is affordable. If such a state has roughly $\tau$ prefix or suffix paths then the time to compute all of them can be distributed among roughly $\tau$ parsings, which is within our $\Oh(nm/\tau)$ time budget. It might be the case though that some (or all) states have very few prefix and suffix paths. Thus, we process the states in groups such that, on average, the total number of prefix or suffix paths in all states in a group is roughly $\tau$. We design a procedure that recovers all such paths in $\Oh(n\cdot \tau)$ space and $\Oh(nm)$ time, which is then distributed among roughly $\tau$ parsings. Applying this within the divide-and-conquer strategy leads to $\Oh(nm+\occ\cdot nm/\tau)$ total time.
 	
As described above, the trade-off algorithm only guarantees that the total time to output all parsings is as claimed. However, it is desirable that
we start obtaining the first few parsings faster. To this end, we slightly tweak the algorithm to obtain the amortised time complexity claimed in \Cref{thm: Amortised}.
	
\paragraph{Related work.}
The \emph{regular expression matching problem} is to determine if $Q$ matches $R$ (without enumerating all the parsings), and it is a fundamental problem in formal language theory and combinatorial pattern matching. The classic textbook solution by Thompson~\cite{Thompson1968} mentioned above solves it in $\Oh(nm)$ time and $\Oh(m)$ space.  Several improvements to the time complexity by polylogarithmic factors have been proposed~\cite{Myers1992,BFC2008,BT2009,BT2010}. Conversely, a conditional lower bound by Backurs and Indyk~\cite{BI2016} shows that we cannot hope to achieve $\Omega((nm)^{1-\varepsilon})$ time assuming the strong exponential time hypothesis (see also~\cite{AB2018}). Note that this implies that our $\Oh(nm)$ preprocessing time is likely optimal within polylogarithmic factors.

Assuming that $Q$ matches $R$, the \emph{regular expression parsing problem} is to compute a (single, arbitrary) parsing of $Q$ with $R$. Several algorithms (implicitly or explicitly) efficiently solve this problem~\cite{DF2000, FrischCardelli2004,kearns1991, Laurikari2000, NH2011, SM2012, DBLP:journals/acta/BilleG22}. In particular, Bille and G{\o}rtz show how to solve it in $\Oh(nm)$ time and $\Oh(n + m)$ space (they also show how to improve the time complexity by polylogarithmic factors, similar to the matching problem).

A few closely related results consider enumerating all \emph{parse trees} rather than the parsing as defined in our setting. Dub{\'e} and Feeley~\cite{DF2000} construct a context-free grammar that represents all parse trees. Borsotti et al.~\cite{BorsottiBCM2021, BorsottiBCM2025} instead construct a deterministic finite-state transducer that outputs a compact DAG representation of all parse trees. These representations encode all possible choices for each concatenation, union, and Kleene-star operation, and thus form a strictly finer notion of parsing than in our setting, i.e., a regular expression may map to many (possibly infinite) such parse trees. 

\paragraph{Overview.}
As a warm-up, we show how to enumerate all $\occ$ parsings in $\Oh(nm+\occ\cdot n)$ time and $\Oh(nm)$ space in \Cref{sec:bigspace}.
This we stress that, while applying the known results on enumerating regular document
spanners might result in the same space complexity, the time complexity would be higher when
measured in the combined complexity~\cite{amarilli2021constant}.
More importantly, this allows us to describe some basic concepts used by the final algorithm, such as the layered graph. Next, we show
the other endpoint of the time-space trade-off. Namely, we show how to enumerate all $\occ$ parsings in $\Oh(\occ\cdot nm)$
time and $\Oh(n+m)$ space in \Cref{sec:smallspace}. The algorithm applies a divide-and-conquer approach that will
serve as a basis for our final method.
Finally, we show that, for any parameter $\tau \le m$, we can enumerate all $\occ$ parsings in $\Oh(nm+\occ\cdot nm/\tau)$ time
and $\Oh(n\tau+m)$ space in \Cref{sec:tradeoff}.
The algorithm is then tweaked in \Cref{sec:amortised} to guarantee that, for every $\occ' \in \{1,\dots,\occ\}$, the first $\occ'$ parsings
are output in $\Oh(nm+\occ'\cdot nm/\tau)$ time and $\Oh(n\tau+m)$ space.
The details of some proofs are deferred to the appendix.

\section{Preliminaries}\label{sec:preliminaries}
\paragraph{Strings.} Let $\Sigma$ be an alphabet, and $Q$ be a sequence over $\Sigma$ of length $n$. For every $1 \leq i \leq n$ by $Q[i]$ we denote the $i$-th character of $Q$. For every $1 \leq i \leq j \leq n$, by $Q[i \dd j]$ we denote the sequence $Q[i] \dots Q[j]$, called a \emph{substring}. We extend the notation and use $Q[j \dd i]$ for a sequence $Q[j] \dots Q[i]$, which is a substring of the \emph{reversed string}, denoted $Q^\rev$, defined as $Q^\rev[i] = Q[n-i+1]$. The substrings $Q[1 \dd i]$ and $Q[j \dd n]$ are called a \emph{prefix} and a \emph{suffix} of $Q$, respectively. By $\varepsilon$ we denote the unique empty string of length zero.

\paragraph{Regular expressions.}
We consider regular expressions over an alphabet $\Sigma$, defined recursively as follows. If $\alpha\in\Sigma$ then $\alpha$ is a regular expression, and so is $\varepsilon$.
If $S$ and $T$ are regular expressions then so are their concatenation $(S)\odot (T)$ and union $(S)|(T)$. If $R$ is a regular expression then so is its star $(R)^{*}$. We will often omit $\odot$ and the brackets when there is no ambiguity.
The language $L(R)$ generated by such an expression $R$ is naturally defined as follows: $L(\alpha)=\{\alpha\}$, $L(\varepsilon)=
\{\varepsilon\}$, $L(ST)=\{xy : x\in L(S), y\in L(T)\}$, $L(S|T) = L(S)\cup L(T)$, $L(R^{*}) = \bigcup_{i\geq 0} L(R^{i})$, where $L(R)^{0}=\{\varepsilon\}$
and $L(R^{i+1}) = L(R^{i} \odot R)$.

\paragraph{Finite automata.}
A \emph{finite automaton} is a tuple $\Aut = (V, E, \Sigma, S, F)$, where $V$ is a set of nodes called \emph{states}, $E \subseteq V \times V \times (\Sigma \cup \{\varepsilon\})$ is a set of directed edges between states called \emph{transitions}, each labelled by a character from $\Sigma \cup \{\varepsilon\}$, $S \subseteq V$ is a set of \emph{start states}, and $F \subseteq V$ is a set of \emph{accepting states}. $\Aut$ is a \emph{deterministic finite automaton} (DFA) if it contains no $\varepsilon$-transitions, has exactly one outgoing transition for each character in $\Sigma$ from every state, and exactly one start state. Otherwise, $\Aut$ is a \emph{nondeterministic finite automaton} (NFA).

Given a string $Q$ and a path $\pi$ in $\Aut$, we say that $\pi$ and $Q$ match if the concatenation of the labels on the transitions in $\pi$ is $Q$. If $\pi$ starts at $s$ and ends at $t$, we say that $\pi$ is an \emph{$s$-$t$ path}. Given a state $s$ in $\Aut$ and a character $\alpha$ we define the \emph{transition} $\delta_\Aut(s, \alpha)$ to be the set of states reachable from $s$ through paths matching $\alpha$ (note that the paths may include transitions labeled $\varepsilon$). For a set of states $S$ we define $\delta_\Aut(S,\alpha) = \bigcup_{s\in S} \delta_\Aut(s,\alpha)$, that is a \emph{state-set transition}. We say that $\Aut$ \emph{accepts} a string $Q$ if there is a path from a state in $S$ to a state in $F$ that matches $Q$. Otherwise, $\Aut$ \emph{rejects} $Q$. We can use a sequence of state-set transitions to test acceptance of a string $Q$ of length $n$ by computing a sequence of state-sets $S_0, \ldots, S_n$, given by $S_0 = \delta_\Aut(S, \varepsilon)$ and $S_i = \delta_\Aut(S_{i-1}, Q[i])$, $i=1, \ldots, n$. We have that $F \cap S_n \neq \emptyset$ iff $\Aut$ accepts $Q$.

\paragraph{Position automaton.} 
Given a regular expression $R$ of size $m$, we can construct an NFA that accepts precisely the strings in $L(R)$ using several classic methods~\cite{MY1960, Glushkov1961, Thompson1968}. In particular, Glushkov~\cite{Glushkov1961} gave an important construction called the \emph{position automaton} or \emph{Glushkov automaton}.
First, we define the set of positions in $R$, denoted $\Pos(R)$, as follows. Let $m$ be the \emph{size} of $R$, also denoted $|R|$, that is, the number of characters from $\Sigma \cup \{\varepsilon\}$, not necessarily distinct, in $R$. The \emph{position} of a character in $R$ is the index of the character in the natural left-to-right order of characters in $R$. Then the set of positions is $\{1, \dots, m\}$.
The position automaton is an $\varepsilon$-free NFA consisting of $m+1$ states and $O(m^2)$ transitions. Each state except the start state corresponds to a position. 
 For $p\in\Pos(R)$, we define $\lab(p)$ as the character at position $p$. We will write $\Pos_{\alpha}(R)$ to denote the subset of $\Pos(R)$ consisting of positions $p$ with $\lab(p)=\alpha$. Next, we define the marked regular expression $\overline{R}$ over an alphabet $\overline{\Sigma} = \Sigma \times \{ 1,\dots, m\}$ by subscripting each character from $\Sigma$ in $R$ with its position. Note that the regular expression may contain $\varepsilon$-characters, even though they are not elements of the alphabet. We include them in the size of the expression and in the indexing of positions, effectively considering marked $\varepsilon$-symbols from $\{\varepsilon\} \times \{1, \dots, m\}$. However, since the position automaton states are primarily considered in the context of characters from the input string (which contains no $\varepsilon$-symbols), these empty characters are merely a minor technical nuisance confined to the tools of \cref{sec:deferred-proofs} and can be ignored in most of the sections.
Note that $\Pos(R)=\Pos(\overline{R})$. Thus, we can define $\overline{\lab}(p)$ as the character at position $p$ that is additionally subscripted by $p$. Then, we define the following:
\begin{align*}
    \first(R) &= \{p \in \Pos(R) \mid \exists s \in \overline{\Sigma}^*, \overline{\lab}(p) \odot s \in L(\overline{R})\} \\
    \last(R) &= \{p \in \Pos(R) \mid \exists s \in \overline{\Sigma}^*, s \odot \overline{\lab}(p) \in L(\overline{R})\} \\
    \follow(R, p) &= \{q \in \Pos(R) \mid \exists s, t \in \overline{\Sigma}^*, s \odot \overline{\lab}(p) \odot \overline{\lab}(q) \odot t \in L(\overline{R})\}
\end{align*}
We then define the position automaton for $R$ as the NFA (with no $\varepsilon$-transitions and only one start state) $\Aut = (V, E, \Sigma, \{0\}, F)$, where $V = \Pos(R) \cup \{0\}$ and:
\begin{align*}
   E &= \{(0, q, \lab(q)) \mid q \in \first(R)\} \; \cup \; \bigcup_{p \in \Pos(R)}\{(p,q, \lab(q)) \mid q \in \follow(R, p)\}, \\
   F &= 
   \begin{cases}
   \{0\} \cup \last(R) & \text{if $\varepsilon \in L(R)$,} \\
   \last(R) & \text{otherwise}
   \end{cases} 
\end{align*}


In the context of this paper we usually refer to $\delta_R$ as the transition function of the position automaton of the regular expression $R$, and abbreviate it to $\delta$.

\paragraph{Notation.} Throughout the paper, $Q$ refers to the input string of length $n$, and $R$ is the regular expression of size $m$, while $\Aut$ is its position automaton. We will state our time and space complexities assuming the standard Word RAM model with word size logarithmic in the size of the input.

\section{Large-Space Algorithm}\label{sec:bigspace}
In this section, we describe how to enumerate all $\occ$ paths in $\Oh(nm + \occ \cdot n)$ time using $\Oh(nm)$ space.
Our algorithm is based on a natural recursion that starts from the single start state 0.
In every recursive call, ideally we would like to  extract and store the at most $\Oh(m)$ edges outgoing from the current state $q$ and labelled with
the next character $Q[i]$ in time proportional to their number,
and recurse on each of them
separately, adding the corresponding character to the current parsing.
Because each recursive call stores $\Oh(m)$ states, and the depth of the recursion is upper bounded by $n$, the total
working space is $\Oh(nm)$.
If every state returned by the transition oracle were guaranteed to extend to a full parsing, we could account for the time to
extract each edge and recurse by charging $\Oh(n)$ time to each parsing.
Since this is not necessarily the case, implementing the above idea requires avoiding extracting transitions that do not extend to a full parsing. To this end, we first reformulate the algorithm using the notion of a layered graph, and then explain how to remove the unnecessary transitions.

\paragraph{Layered graph.}
Instead of describing the enumeration algorithm as a depth-first search from state $0$ in $\Aut$, branching, at depth $i$, on all $Q[i]$-labelled successors of the
current state, we lift $\Aut$ to a layered graph. This allows us to work with all states reached at the same depth of the recursive traversal together.
We associate the states of the position automaton with the positions of the input string by introducing $n+1$ \emph{layers} of states. For each $i \in \{0, \dots, n-1\}$, we add an edge from the copy of state $p$ on layer $i$ to the copy of state $q$ on layer $i+1$ whenever the position automaton transitions from $p$ to $q$ upon reading character $Q[i+1]$. The resulting DAG effectively embeds the position automaton into the input string.

The \emph{layered graph} of $\Aut$ and $Q$ is the directed acyclic graph $\Lay = \Lay(\Aut, Q)$ with vertex set
\[
V(\Lay) \;=\; \bigcup_{i=0}^{n} V_i, \qquad V_i \;=\; \{i\} \times V,
\]
and edge set
\[
E(\Lay) \;=\; \big\{\,((i-1, q), (i, q')) \;\big|\; 1 \le i \le n,\ (q, q', Q[i]) \in E\,\big\}.
\]
The vertex $(0, 0) \in V_0$ is the \emph{source} of $\Lay$, and the set $\{n\} \times F \subseteq V_n$ is the set of \emph{sinks}.

We refer to $V_i$ as the $i$-th \emph{layer} of $\Lay$.
The layered graph has $\Oh(nm)$ vertices and up to $\Theta(nm^2)$ edges in the worst case. We will not store the edges of $\Lay$ directly; we will use \Cref{lemma: transition function} together with \emph{relabelling} described next to enumerate them on demand.

Our approach consists of two phases: a preprocessing step that prunes the vertices on each layer, followed by a recursive search that outputs the solutions.

\paragraph{State-set transitions on position automata.} We need a number of algorithmic tools to efficiently compute state-set transitions. A recent result~\cite[Theorem 1.1]{DBLP:conf/soda/BilleG24} gave a an $\Oh(m)$ space representation of the position automaton that supports computing state-set transitions $\delta(S, \alpha)$ for any set of states $S$ and character $\alpha$ in time $\Oh(|S|\log \log (m/|S|) + |\delta(S, \alpha)|)$. We show in \Cref{sec:deferred-proofs} how to modify this result to support a state-set transition for a single state $p$ and a \emph{fixed} character $\alpha$ in time $\Oh(|\delta(p, \alpha)| + 1)$.
\begin{restatable}[Transition oracle]{lemma}{blackboxtransitionfunction}
\label{lemma: transition function}
Given a regular expression $R$ of size $m$ and a fixed character $\alpha \in \Sigma$, we can construct in $\Oh(m)$ time and space a data structure supporting the following query: given a state $p$ of the position automaton of $R$, return $\delta(p, \alpha)$ in time $\Oh(|\delta(p, \alpha)| + 1)$.
\end{restatable}
We will refer to this as the \emph{transition oracle}. Note that the time bound is optimal since the output has size $\Omega(|\delta(p, \alpha)|)$. We also need an algorithm for the position automaton that allows us to compute state-set transitions for any set of states and characters in $\Oh(m)$ time.
\begin{restatable}[State-set transition algorithm]{lemma}{blackboxsettransition}
\label{lemma: set transition}
    Given a regular expression $R$ of size $m$, a character $\alpha \in \Sigma$, and a set $S$ of states of the position automaton of $R$, we can compute $\delta(S,\alpha)$ in $\Oh(m)$ time and space. 
\end{restatable}
We will refer to this as the \emph{state-set transition algorithm}. A straightforward way to obtain this result is to apply the well-known mapping between states in the position automaton $\Aut_\Pos$ and states in Thompson's automaton $\Aut_T$~\cite{AM2006, BHMMR2019, GPW1998}. Specifically, we map the state set $S$ in $\Aut_\Pos$ to the corresponding state set in $\Aut_T$, simulate the state-set transition in $\Aut_T$, and map the resulting state-set back to $\Aut_\Pos$. Since we can construct and simulate $\Aut_T$ in $\Oh(m)$ time and space and implement the mapping in $\Oh(m)$ time, the result follows.



Throughout this section we use the transition oracle only on a single fixed character per instance: each transition between consecutive layers $i$ and $i+1$ of $\Lay$ is associated with one character $Q[i]$, and the oracle for that layer is built once and queried as needed. A naive traversal over the transitions returned by the oracle can be far from output sensitive, since a prefix path could expand into dead-end states that cannot be extended to a full parsing. To prevent that, we restrict the state-set transitions at each layer to include only states that can eventually reach a sink. Rather than modifying the layered graph or oracle itself to enforce this constraint, we achieve it by applying the oracle to a slightly tweaked regular expression.

\paragraph{Relabelling.} Fix a sentinel symbol $\bot \notin \Sigma$. For a regular expression $R$ over $\Sigma$ and a set of positions $P \subseteq \Pos(R)$, the \emph{relabelled} regular expression $R^P$ is obtained from $R$ by replacing the label of each position $p \in P$ by $\bot$. The two expressions $R$ and $R^P$ have identical parse trees (see \cref{sec:deferred-proofs}) and the same set of positions, and hence by the construction of the position automaton \cite[Section~2]{DBLP:conf/soda/BilleG24}, identical underlying digraphs: $R$ and $R^P$ induce the same state set $V$ and the same edge set when considered as unlabelled directed graphs; only the labels of the transitions \emph{into} positions in $P$ differ, having been relabelled from $\lab(p)$ to $\bot$. Consequently, for every state $q \in V$ and every character $\alpha \neq \bot$,
$\delta_{R^P}(q, \alpha) \;=\; \delta_R(q, \alpha) \setminus P$,
and the analogous identity holds for sets of states. By taking $P$ to be precisely the set of positions we wish to suppress from a query, this lets us obtain the desired pruned output in time linear in its size, irrespective of the size of $\delta_R(q, \alpha)$. Combining the relabelling with \Cref{lemma: transition function} results in the following corollary:

\begin{corollary}\label{cor:relabelling} 
    Given a regular expression $R$ of size $m$ and a set of positions $P \subseteq \Pos(R)$, we can construct a relabelled expression $R^P$ and an associated transition oracle $\mathcal{D}$ for a given character $\alpha \in \Sigma$ in $\Oh(m)$ time and space. For any state $p \in V$, $\mathcal{D}$ computes the transition $\delta_R(p, \alpha) \setminus P$ in $\Oh(|\delta_R(p, \alpha) \setminus P| + 1)$ time.
\end{corollary}

\paragraph{Feasible sets.} To bound the cost of a depth-first traversal by the total length of the produced parsings, we precompute, for each layer, the set of states of $\Aut$ that can reach any sink state. For each $i \in \{0, \dots, n\}$ the \emph{feasible set of layer $i$} is defined as
    \[
        \Gamma_i = \{q \in V \mid \text{$\Lay$ contains a directed path from $(i, q)$ to a sink and $\lab(q)=Q[i]$}\}
    \]
Equivalently, $q_i \in \Gamma_i$ iff the label of $q_{i}$ is $Q[i]$ and there exist states $q_{i+1}, \dots, q_n \in V$ with $q_n\in F$
and $(q_{j-1}, q_{j}, Q[j]) \in E$, for every $j = \{i+1, \dots, n\}$. The condition $\lab(q)=Q[i]$ is only to make computing the feasible
sets easier to describe; our algorithm will not attempt to check if other states belong there anyway.

To compute the feasible sets using the algorithm from \Cref{lemma: set transition}, we characterise $\Gamma_i$ in terms of the \emph{reversed regular expression}. The reversed regular expression of $R$, denoted $R^{\rev}$, is obtained by swapping the arguments
to every concatenation and union present in $R$. The character at position $i$ in $R$ corresponds to the character at position $m-i+1$ in $R^{\rev}$.

 Let $\Aut_{R^{\rev}}$ be the position automaton of $R^{\rev}$. As $\Aut$ and $\Aut_{R^{\rev}}$ share the same node set (except for the additional start state), we identify their states. The following claim establishes the correspondence of paths in both automata:

\begin{claim}\label{claim: reverse expression}
    For any state $q$ in $\Aut$ the number of paths from $q$ to an accepting state matching string $Q$ is the number of paths from $0$ to $q$ in $\Aut_{R^{\rev}}$ matching $Q^{\rev} \cdot \lab(q)$.
\end{claim}

It follows that the feasible set of layer $i$ is exactly the set of states reachable from $0$ in $\Aut_{R^{\rev}}$ by a path matching $Q[n \dd i]$. Finally, we apply \Cref{lemma: set transition} to the reversed expression and the input string to compute the feasible sets in $\Oh(nm)$ time and space.



\paragraph{Pruning.} \label{par: pruning}
Once the feasible sets are precomputed, we can describe the edge-pruning mechanism. It eliminates redundant transitions,
guaranteeing that the time is output-sensitive.

For each $i \in \{1, \dots, n\}$, let $P_i = \{q \in \Pos(R) \mid \lab(q) = Q[i] \text{ and } q \notin \Gamma_i\}$ be the set of the positions of $R$ labelled with $Q[i]$ that are pruned in $V_i$. We define the \emph{pruned transition oracle} for layer $i$ as a transition oracle of \Cref{lemma: transition function} built for $R^{P_i}$ and $Q[i]$. We get, for every state $q \in V$, $\delta_{R^{P_i}}(q, Q[i]) = \delta_R(q, Q[i]) \setminus P_i = \delta_R(q, Q[i]) \cap \Gamma_i$, that is, the pruned oracle reports exactly the successors of $q$ labelled with $Q[i]$ that are feasible in layer $i$. Computing $P_i$ from $\Gamma_{i}$ takes $\Oh(m)$ time, given the bitvector of feasible states; preparing the relabelling of $R$ takes $\Oh(m)$ time, and constructing the oracle takes another $\Oh(m)$ time, so $\Oh(nm)$ overall. Storing all $n$ pruned oracles uses $\Oh(nm)$ space.

\paragraph{Path enumeration algorithm.} We begin by preprocessing the feasible state sets from $\Gamma_n$ down to $\Gamma_1$. Using these precomputed sets, we then construct the pruned transition oracles $\mathcal{D}_1, \dots, \mathcal{D}_n$. The enumeration traversal is initiated at layer $0$ from state $0$ by invoking \textsc{Extend}($0,0$). At each step $i$, the algorithm queries the pruned oracle $\mathcal{D}_{i+1}$ to extract all reachable states in $\Gamma_{i+1}$, recursing on each successor. This backtracking process continues until the search reaches the final layer $n$, where it terminates and reports the full parsing stored in the global vector $\pi$. The algorithm is formalised in \Cref{big case pseudocode}.

\begin{algorithm}[h]
\caption{Path enumeration} \label{big case pseudocode}
\begin{algorithmic}[1]
    \Procedure{Extend}{$p, i$}
        \If{$i = n$}
            \State \textbf{report} solution stored in $\pi$
            \State \Return
        \EndIf
        \State $S \gets \mathcal{D}_{i+1}(p)$ \Comment{Retrieve reachable states in $\Gamma_{i+1}$}
        \For{\textbf{each} state $q \in S$}
            \State $\pi[i+1] \gets q$
            \State \Call{Extend}{$q, i+1$}
        \EndFor
        \State \Return
    \EndProcedure

    \Statex

    \Procedure{EnumeratePaths}{}
        \State Preprocess layers $\Gamma_1, \dots, \Gamma_n$ and pruned oracles $\mathcal{D}_1, \dots, \mathcal{D}_{n}$
        \State Initialise global vector $\pi$ of length $n$
        \State \Call{Extend}{$0, 0$}
    \EndProcedure

\end{algorithmic}
\end{algorithm}

\paragraph{Complexity.}
By construction, every state visited during the recursion belongs to at least one path reaching an accepting state in $\Gamma_n$. According to \Cref{cor:relabelling}, the time required to retrieve $S = \delta(p, \alpha) \cap \Gamma_{i+1}$ is proportional to $|S|$.
We can therefore charge a constant cost to each transition $(p, q)$ explored by the algorithm. Since each of the $\occ$ reported paths consists of exactly $n$ transitions, the total time spent in the recursive search is $\Oh(\occ \cdot n)$. Combined with the $\Oh(nm)$ preprocessing time for constructing the state sets and the structures $\mathcal{D}_i$, the total time complexity is $\Oh(nm + \occ \cdot n)$.

Regarding the space complexity, computing and storing the feasible state sets requires $\Oh(nm)$ space. All pruned transition oracles across the layers also consume $\Oh(nm)$ space in total. During the recursive enumeration, at each depth $i \in \{0, \dots, n-1\}$ we store at most $m+1$ active states. This contributes an additional $\Oh(nm)$ space in the worst case.

\section{Small-Space Algorithm}\label{sec:smallspace}
We now show how to achieve $\Oh(\occ \cdot nm)$ time and $\Oh(n + m)$ space. To do so, we design a divide-and-conquer approach that attempts to apply the following tool whenever possible.

\begin{restatable}[Parsing algorithm~\cite{DBLP:journals/acta/BilleG22}]{lemma}{blackboxparsing}
\label{lemma: parsing}
Given a regular expression $R$ of size $m$, a string $Q$ of length $n$, an initial state $s$ and a target state $t$ in the position automaton of $R$, we can in $\Oh(nm)$ time and $\Oh(n + m)$ space find an $s$-$t$ path labelled with $Q$.
\end{restatable}
We note that the original result~\cite{DBLP:journals/acta/BilleG22} is stated in terms of an accepting path, but it is straightforward to adapt it to an arbitrary $s$-$t$ path with the same complexity.

We will also need the following tool, see \cref{sec:deferred-proofs} for the proof.
\begin{restatable}[Counting algorithm]{lemma}{blackboxcounting}
\label{lemma: path counting}
Given a regular expression $R$ of size $m$, a string $Q$ of length $n$, a set of source states $S$ and a set of sink states $T$ in the position automaton of $R$, and a threshold parameter $\tau \leq m$, we can in $\Oh(nm)$ time and $\Oh(n + m)$ space determine, for every state $t \in T$, the minimum of $\tau+1$ and the number of $s$-$t$ paths labelled with $Q$, where $s \in S$. We refer to this as the \emph{capped} number.
\end{restatable}

\begin{figure}[t]
    \centering
\tikzset{
  layer/.style={
    draw=gray!50, fill=gray!5, rounded corners=4pt,
    minimum width=0.3cm, minimum height=2.8cm, thick
  },
  mid layer/.style={
    draw=gray!50, fill=white, rounded corners=4pt,
    minimum width=0.3cm, minimum height=2.8cm, thick
  },
  actmid layer/.style={
    draw=blue!60!black, fill=white, rounded corners=4pt,
    minimum width=0.3cm, minimum height=2.8cm, thick
  },
   instance/.style={
    draw=gray!80!black, rounded corners=4pt,
    minimum height=2.8cm, dotted, thin
  },
   actinstance/.style={
    draw=blue!80!black, rounded corners=4pt,
    minimum height=2.8cm, dotted, thin
  },
  instance background/.style={
    draw=gray!80!black, fill=gray!5, rounded corners=4pt,
    minimum height=2.8cm
  },
  actinstance background/.style={
    draw=blue!80!black, fill=blue!4, rounded corners=4pt,
    minimum height=2.8cm
  },
  vnode/.style={
    circle, draw=gray!70, fill=white, inner sep=0pt, minimum size=3pt
  },
  fixed/.style={
    circle, draw=gray!80!black, fill=gray!80!black,
    inner sep=0pt, minimum size=3pt
  },
  special/.style={
    circle, draw=blue!80!black, fill=blue!4,
    inner sep=0pt, minimum size=3pt
  },
  active special/.style={
    circle, draw=blue!80!black, fill=blue!80!black,
    inner sep=0pt, minimum size=3pt
  },
  e path/.style={-, >=stealth, black}
}

\begin{subfigure}[b]{0.48\textwidth}
  \centering
  \resizebox{\linewidth}{!}{%
  \begin{tikzpicture}
    \useasboundingbox (-0.4, -1.7) rectangle (5.2, 1.9);
    \draw[actinstance background] (0, -1.5) rectangle (4.8, 1.5);
    \node[layer] (L1) at (0,0) {};
    \node at (1.2,0) {$\dots$};
    \node[actmid layer] (LM) at (2.4,0) {};
    \node at (3.6,0) {$\dots$};
    \node[layer] (Lm) at (4.8,0) {};

    \node[above=3pt of L1, font=\scriptsize] {$\{s\}$};
    \node[above=3pt of LM, font=\scriptsize\bfseries, color=blue!80!black] {$\mathcal{M}$};
    \node[above=3pt of Lm, font=\scriptsize] {$F$};

    \draw[actinstance] (0, -1.5) rectangle (4.8, 1.5);

    \node[fixed] (s) at (0, 0) {};

    \node[special] (m1) at (2.4, 0.9) {};
    \node[special] (p) at (2.4, 0.35) {};
    \node[special] (m2) at (2.4, -0.3) {};
    \node[special] (m3) at (2.4, -1.05) {};

    \node[vnode] (w1) at (4.8, 0.7) {};
    \node[fixed] (t) at (4.8, -0) {};
    \node[vnode] (w2) at (4.8, -0.7) {};

    \node[left=1pt of s, font=\scriptsize] {$s$};
    \node[right=1pt of t, font=\scriptsize] {$t$};
  \end{tikzpicture}%
  }
  \caption{Initial search from $s$ to $t$, firstly calculating the middle layer.}
  \label{fig:step1}
\end{subfigure}%
\hfill
\begin{subfigure}[b]{0.48\textwidth}
  \centering
  \resizebox{\linewidth}{!}{%
  \begin{tikzpicture}
    \useasboundingbox (-0.4, -1.7) rectangle (5.2, 1.9);
    \draw[actinstance background] (0, -1.5) rectangle (2.4, 1.5);
    \draw[instance background] (2.4, -1.5) rectangle (4.8, 1.5);
    \node[layer] (L1) at (0,0) {};
    \node at (1.2,0) {$\dots$};
    \node[actmid layer] (LM) at (2.4,0) {};
    \node at (3.6,0) {$\dots$};
    \node[layer] (Lm) at (4.8,0) {};

    \node[above=3pt of L1, font=\scriptsize] {$\{s\}$};
    \node[above=3pt of LM, font=\scriptsize\bfseries, color=blue!80!black] {$\mathcal{M}$};
    \node[above=3pt of Lm, font=\scriptsize] {$F$};

    \draw[actinstance] (0, -1.5) rectangle (2.4, 1.5);
    \draw[instance] (2.4, -1.5) rectangle (4.8, 1.5);

    \node[fixed] (s) at (0, 0) {};

    \node[special] (m1) at (2.4, 0.9) {};
    \node[active special] (p) at (2.4, 0.35) {};
    \node[special] (m2) at (2.4, -0.3) {};
    \node[special] (m3) at (2.4, -1.05) {};

    \node[vnode] (w1) at (4.8, 0.7) {};
    \node[fixed] (t) at (4.8, -0) {};
    \node[vnode] (w2) at (4.8, -0.7) {};

    \node[left=1pt of s, font=\scriptsize] {$s$};
    \node[right=1pt of t, font=\scriptsize] {$t$};
  \end{tikzpicture}%
  }
  \caption{Algorithm chooses the middle state, and defines two recursive subproblem instances.}
  \label{fig:step2}
\end{subfigure}

\vspace{1.2em}

\begin{subfigure}[b]{0.48\textwidth}
  \centering
  \resizebox{\linewidth}{!}{%
  \begin{tikzpicture}
    \useasboundingbox (-0.4, -1.7) rectangle (5.2, 1.9);
    \draw[instance background] (0, -1.5) rectangle (1.2, 1.5);
    \draw[actinstance background] (2.4, -1.5) rectangle (3.6, 1.5);
    \draw[instance background] (3.6, -1.5) rectangle (4.8, 1.5);
    \node[layer] (L1) at (0,0) {};
    \node at (0.6,0) {$\dots$};
    \node[layer] (LM') at (1.2,0) {};
    \node[layer] (LM) at (2.4,0) {};
    \node at (3,0) {$\dots$};
    \node[actmid layer] (LM'') at (3.6,0) {};
    \node at (4.2,0) {$\dots$};
    \node[layer] (Lm) at (4.8,0) {};

    \node[above=3pt of LM', font=\scriptsize\bfseries] {$\mathcal{M}'$};
    \node[above=3pt of LM'', font=\scriptsize\bfseries, color=blue!80!black] {$\mathcal{M}''$};

    \draw[instance] (0, -1.5) rectangle (1.2, 1.5);
    \draw[actinstance] (2.4, -1.5) rectangle (3.6, 1.5);
    \draw[instance] (3.6, -1.5) rectangle (4.8, 1.5);

    \node[fixed] (s) at (0, 0) {};

    \node[vnode] (m11) at (1.2, 0.55) {};
    \node[fixed] (p11) at (1.2, -0.55) {};

    \node[vnode] (m1) at (2.4, 0.9) {};
    \node[fixed] (p) at (2.4, 0.35) {};
    \node[vnode] (m2) at (2.4, -0.3) {};
    \node[vnode] (m3) at (2.4, -1.05) {};

    \node[special] (m12) at (3.6, 0.9) {};
    \node[active special] (p12) at (3.6, 0) {};
    \node[special] (m13) at (3.6, -0.9) {};

    \node[vnode] (w1) at (4.8, 0.7) {};
    \node[fixed] (t) at (4.8, 0) {};
    \node[vnode] (w2) at (4.8, -0.7) {};

    \node[fixed] (pt1) at (1.5, -1) {};
    \node[fixed] (pt2) at (1.8, -0.2) {};
    \node[fixed] (pt3) at (2.1, 0.8) {};

   \draw[e path] (p11) .. controls (1.35, -0.55) and (1.35, -1) ..  (pt1)
                 (pt1) .. controls (1.65, -1) and (1.65, -0.2) ..  (pt2)
                 (pt2) .. controls (1.95, -0.2) and (1.95, 0.8) ..  (pt3)
                 (pt3) .. controls (2.25, 0.8) and (2.25, 0.35) ..  (p);  

    \node[left=1pt of s, font=\scriptsize] {$s$};
    \node[right=1pt of t, font=\scriptsize] {$t$};
    \end{tikzpicture}%
  }
  \caption{Instances choose their middle states, finding the unique path with \cref{lemma: parsing} when possible.}
  \label{fig:step3}
\end{subfigure}%
\hfill
\begin{subfigure}[b]{0.48\textwidth}
  \centering
  \resizebox{\linewidth}{!}{%
  \begin{tikzpicture}
    \useasboundingbox (-0.4, -1.7) rectangle (5.2, 1.9);
    \node[fixed] (s) at (0, 0) {};

    \node[fixed] (p1) at (0.3, 1) {};
    \node[fixed] (p2) at (0.6, 0.7) {};
    \node[fixed] (p3) at (0.9, 0) {};

    \node[fixed] (m1) at (1.2, -0.55) {};

    \node[fixed] (p4) at (1.5, -1) {};
    \node[fixed] (p5) at (1.8, -0.2) {};
    \node[fixed] (p6) at (2.1, 0.8) {};

    \node[fixed] (m2) at (2.4, 0.35) {};

    \node[fixed] (p7) at (2.7, -0.5) {};
    \node[fixed] (p8) at (3, 0.2) {};
    \node[fixed] (p9) at (3.3, -0.8) {};

    \node[fixed] (m3) at (3.6, 0) {};

    \node[fixed] (p10) at (3.9, -0.3) {};
    \node[fixed] (p11) at (4.2, -1) {};
    \node[fixed] (p12) at (4.5, -0.5) {};

    \node[fixed] (t) at (4.8, 0) {};

    \draw[e path] (s)   .. controls (0.15, 0)    and (0.15, 1)     .. (p1)
                 (p1)  .. controls (0.45, 1)    and (0.45, 0.7)   .. (p2)
                 (p2)  .. controls (0.75, 0.7)  and (0.75, 0)     .. (p3)
                 (p3)  .. controls (1.05, 0)    and (1.05, -0.55) .. (m1)
                 (m1)  .. controls (1.35, -0.55) and (1.35, -1)   .. (p4)
                 (p4)  .. controls (1.65, -1)   and (1.65, -0.2)  .. (p5)
                 (p5)  .. controls (1.95, -0.2) and (1.95, 0.8)   .. (p6)
                 (p6)  .. controls (2.25, 0.8)  and (2.25, 0.35)  .. (m2)
                 (m2)  .. controls (2.55, 0.35) and (2.55, -0.5)  .. (p7)
                 (p7)  .. controls (2.85, -0.5) and (2.85, 0.2)   .. (p8)
                 (p8)  .. controls (3.15, 0.2)  and (3.15, -0.8)  .. (p9)
                 (p9)  .. controls (3.45, -0.8) and (3.45, 0)     .. (m3)
                 (m3)  .. controls (3.75, 0)    and (3.75, -0.3)  .. (p10)
                 (p10) .. controls (4.05, -0.3) and (4.05, -1)    .. (p11)
                 (p11) .. controls (4.35, -1)   and (4.35, -0.5)  .. (p12)
                 (p12) .. controls (4.65, -0.5) and (4.65, 0)     .. (t);

    \node[left=1pt of s, font=\scriptsize] {$s$};
    \node[right=1pt of t, font=\scriptsize] {$t$};
    \end{tikzpicture}%
  }
  \caption{The final $s$-$t$ path reconstructed and returned by the algorithm.}
  \label{fig:step4}
\end{subfigure}
    \caption{Visualisation of the small-space algorithm, blue box is the current instance.}
    \label{fig:small}
\end{figure}

The divide-and-conquer strategy is applied to the layers of the graph. Let $M = \lfloor n/2 \rfloor$ denote the index of the middle layer, and let $\mathcal{M} \subseteq V$ be the set of states $p$ on layer $M$ that lie on some path from the source $(0,0)$ to a sink $(n,t)$, for any $t \in F$. By definition, every such $0$-$t$ path must cross the middle layer at exactly one state $p \in \mathcal{M}$. Consequently, any $0$-$t$ path can be decomposed into two independent parts intersecting at $p$: a prefix path from $0$ to $p$ labelled $Q[1 \dd M]$, and a suffix path from $p$ to $t$ labelled $Q[M+1 \dd n]$. The set of all $0$-$t$ paths passing through $p$ is precisely the Cartesian product of these prefix and suffix path sets.

Storing these path sets directly would result in large space usage. Instead, we delegate the enumeration to the left and right subproblems recursively. The subproblems repeat the process of finding a middle state and splitting their paths until they reach a base case containing only a single path. By \cref{lemma: parsing}, we can extract this single path in linear space.

We will define a recursive data structure parameterised by the source and sink state $s$ and $t$, and the indices $L, R$ corresponding to substring $Q[L \dd R]$ of the input, responsible for the enumeration of all $s$-$t$ paths labelled with the substring. Using functions provided by the structure we will simulate a double nested loop: iterating over all the states of $\mathcal{M}$, called \emph{middle states}, and for each state $p$ of the set combining all $s$-$p$ paths with all $p$-$t$ paths. This is visualised in Figure~\ref{fig:small}.
Before defining the data structure, we show how to identify the set $\mathcal{M}$ for the current subproblem.

\paragraph{Middle layer classification.}
Let $s, t \in V$ and $L, R \in \{0, \dots, n\}$ be parameters of the subproblem.
A state $p \in V$ in the middle layer $M = \lfloor (L+R)/2 \rfloor$ is a candidate if there exists at least one $s$-$p$ path labelled $Q[L \dd M]$ and at least one $p$-$t$ path labelled $Q[M+1 \dd R]$.

To determine whether the left and right subproblem require further recursion or form a base case, we count the paths. Let $\mathcal{L}_p$ denote the number of $s$-$p$ paths, and $\mathcal{R}_p$ the number of $p$-$t$ paths, for any $t \in F$. We compute these multiplicities within $\Oh((R-L) + m)$ space using the algorithm from \cref{lemma: path counting} with a threshold parameter $\tau = 1$:

\begin{enumerate}
    \item \textbf{Forward pass:} We execute the algorithm on the regular expression $R$ over the string $Q[L \dd M]$ with source set $\{s\}$ and target set $V$. This yields the capped count $\mathcal{L}_p \in \{0, 1, 2\}$ for all $p \in V$.
    \item \textbf{Backward pass:} Using \cref{claim: reverse expression}, we reduce counting $p$-$t$ paths to counting $t$-$p$ paths in the reversed automaton. We run the algorithm on the reversed expression $R^{\rev}$ over the reversed string fragment, i.e. $Q[R \dd M]$, with source set $\{t\}$ and target set $V$. This yields the capped count $\mathcal{R}_p \in \{0, 1, 2\}$ ($2$ corresponding to more than 1 solution) for all $p \in V$.
\end{enumerate}

The set $\mathcal{M}$ is formed by the states $p$ where $\mathcal{L}_p \geq 1$ and $\mathcal{R}_p \geq 1$. We fix the order of states (for example in the natural left-to-right order). Combining both passes computes these counts in $\Oh((R-L)m)$ time and $\Oh((R-L) + m)$ space.
To make sure that the space is bounded by $\Oh(n + m)$, we do not store the entirety of $\mathcal{M}$ across recursive calls. Instead, we recalculate the forward and backward passes on the fly whenever we need to find the next middle state.

\subsection{Data Structure}
We implement the divide-and-conquer algorithm with a recursive data structure. All instances of the data structure write their solutions to the global output vector $\pi$. An instance of this structure is responsible for enumerating all $s$-$t$ paths labelled $Q[L \dd R]$ and maintains:

\begin{itemize}
    \item \textbf{Parameters:} The indices $L, R \in \{0, \dots, n\}$ and the position automaton states $s, t \in V$.
    \item \textbf{Active state:} A state $p \in \mathcal{M}$ representing the current middle state.
    \item \textbf{Child structures:} Data structures $\lChild, \rChild$ corresponding to subproblems parameterised by $L, M, s, p$ and $M, R, p, t$, respectively.
\end{itemize}

The structure supports three functions:
\begin{itemize}
    \item \textsc{Construct}($L, R, s, t$): initialises the parameters, sets the active state $p$ to a placeholder, prepares the child structures, and immediately invokes \textsc{Next}() to find the first path.
    \item \textsc{Next}(): Proceeds to the next $s$-$t$ path, writing it into the corresponding entries of the global output vector $\pi$ and returning success. If no paths remain, it returns failure.
    \item \textsc{Destroy}(): Recursively destroys the child structures and frees local memory.
\end{itemize}

The main thrust of the algorithm is in the \textsc{Next}() function, which simulates a double nested loop over the prefix and suffix paths for each middle state $p$. To optimise the complexity we intuitively want the loop over the side with a smaller path count to be the outer loop and the other one to be the inner loop. This ensures that each path returned by the outer loop is combined with as many inner loop paths as possible, without "resetting" the structure, minimising the cost of re-evaluations of the inner loop. Because our counting algorithm caps the number of solutions to a value in $\{0, 1, 2\}$ ($2$ indicating the number of solutions exceeds $1$), we are not able to compare $\mathcal{L}_p$ and $\mathcal{R}_p$ when they both exceed $1$. Fortunately, it is sufficient to set the loop order only when one count is exactly $1$ and the other is $>1$. If both sides yield the same value, the tie is broken arbitrarily.

For a specific middle state $p$, we retrieve its counters $\mathcal{L}_p$ and $\mathcal{R}_p$. If a counter is exactly $1$, that side forms a base case. We apply \Cref{lemma: parsing} to extract the single path and write it directly to the output vector. For uniformity, base cases are treated as data structures that yield one path and return failure on all subsequent calls. If a counter exceeds $1$, we recursively invoke \textsc{Construct}() with the corresponding parameters: $L, M, s, p$ or $M, R, p, t$.

When \textsc{Next}() is called to yield the next $s$-$t$ path, it proceeds as follows. Firstly, it calls \textsc{Next}() on the inner loop structure. If successful, the child structure writes its subpath to the global vector, and the current structure returns success. If the inner loop call returns failure (meaning its paths are exhausted), the structure attempts to advance the outer loop by calling \textsc{Next}() on the outer loop child structure. If the outer call succeeds, the substructure yielded a new path. The inner structure is destroyed and reconstructed from scratch, using \textsc{Destroy} and \textsc{Construct}, to restart its enumeration and set the first path to the global vector. The instance then returns success. If the outer structure also returns failure, all $s$-$p$-$t$ paths have been enumerated. The instance destroys both child structures, recalculates the forward and backward passes to find the next middle state $p \in \mathcal{M}$, and initialises new children for $p$. If no further states remain in $\mathcal{M}$, the instance returns failure.

\subsection{Complexity Analysis}\label{subs: small case analysis}

To upper bound the time complexity, we proceed by induction.
Consider a recursive subproblem on an input string of length $\ell$ with a regular expression of size $m$. Let $\occ \geq 1$ denote the number of paths within this subproblem. We show in \Cref{sec:small analysis} that the total time $T(\occ, \ell)$ spent enumerating these paths satisfies
\[ T(\occ, \ell) \;\le\; 4 \cdot \occ \cdot \ell m . \]
This establishes that the time complexity of our algorithm is $\Oh(occ\cdot nm)$.

\section{Trade-Off Algorithm}\label{sec:tradeoff}

In this section we will extend
the recursive algorithm to show that, for any parameter $\tau \leq m$, we can enumerate
all $\occ$ parsings in $\Oh(nm+\occ \cdot nm/\tau)$ time and $\Oh(n\tau+m)$ space.

We will need the following tool, see \cref{sec:deferred-proofs} for the proof.
\begin{restatable}[Enumerating algorithm]{lemma}{blackboxpaths}
\label{lemma: path enumeration black box}
Given a regular expression $R$ of size $m$, a string $Q$ of length $n$, an initial state $s$, a set of target states $T$ in the position automaton of $R$, and a parameter $\tau$, we can in $\Oh(nm)$ time and $\Oh(n\tau + m)$ space find all $s$-$t$ paths for $t\in T$ labelled with $Q$, provided that the total number of such paths is at most $\tau$.
\end{restatable}

We define a recursive structure that generalises the approach from \Cref{sec:smallspace} by incorporating a parameter $\tau \leq m$ to balance recursion with preprocessing multiple paths. We again maintain a single global output vector $\pi$ that stores the current path. The enumeration is also based on recursively splitting the paths by their middle state, called the active state, and simulating a double nested loop. In \cref{sec:smallspace}, \textsc{Next}() simulated nested loops over individual middle states $p \in \mathcal{M}$, recursing further until reaching a base case with a single path (extracted via \cref{lemma: parsing}). In our trade-off setting, we have enough space to precompute and explicitly store up to $\Oh(\tau)$ paths, allowing us to make the inner loops more efficient, as this eliminates frequent recursive calls.

However, we must ensure that subproblems yield a sufficient number of paths. If multiple middle states generate only a tiny number of paths each (e.g., exactly $1$), processing them individually would result in huge time overhead, causing the running time to degenerate to that of \cref{sec:smallspace}. To prevent this, we classify middle states as either \emph{heavy} or \emph{light}, depending on the number of solutions they provide. We process heavy states individually, but aggregate multiple light middle states into \emph{groups} that collectively yield at least $\tau$ paths, extracting all of their paths together.
We define the recursive structure first, then we mention how to compute the set of middle states, and then explain the iterative nested loop simulation.

\subsection{Data Structure}
Given parameters $L, R \in \{0, \dots, n\}$ and $s, t \in V$, the goal of the following data structure is to output all $s$-$t$ paths labelled $Q[L \dd R]$.
Each instance has the same interface as in \Cref{sec:smallspace}: \textsc{Construct}($L, R, s, t$),  \textsc{Next}(), and \textsc{Destroy}().
\textsc{Construct} and \textsc{Destroy} functions are implemented as in \cref{sec:smallspace}.
We postpone the implementation of \textsc{Next}() for after we define the rest of the data structure.

Recall $\mathcal{M} = \{p_1, \dots, p_k\}$ consists of states in the middle layer that lie on at least one $s$-$t$ path, and that the structure enumerates the paths by iterating through states of $\mathcal{M}$, choosing the active state $p$.
For the rest of this subsection, we identify $\mathcal{M}$ with the sorted array of states in the set.

To support grouping and explicit path storage, each instance of the recursive data structure maintains the following local fields:
\begin{enumerate}[label=(\roman*)]
    \item \textbf{Parameters:} The indices $L, R \in \{0, \dots, n\}$ and position automaton states $s, t \in V$.
    \item \textbf{Active state}: Index $i_\mathcal{M}$, such that $\mathcal{M}[i_\mathcal{M}]$ is the active state $p$.
    \item \textbf{Group:} An array $G = \{p'_1, \dots, p'_{k'}\}$ of states consisting of either a single heavy middle state or a batch of light middle states, and $i_G$ such that $G[i_G]$ is the active state $p$.
    \item \textbf{Group type:} $\flagbit$ set to \texttt{light} ($\leq \tau$) or \texttt{heavy} ($>\tau$), denoting the current group type.
    \item \textbf{Child structures:} Data structures $\lChild, \rChild$ corresponding to subproblems parameterised by $L, M, s, p$ and $M, R, p, t$, respectively.
    \begin{itemize}
        \item If $\flagbit = \text{\texttt{heavy}}$, $\lChild$ and $\rChild$ are data structures recursively built for $L, M, s, p$ and $M, R, p, t$, respectively.
        \item If $\flagbit = \text{\texttt{light}}$, $\lChild$ and $\rChild$ are precomputed arrays of paths $P_l[i]$ and $P_r[i]$ for $1 \le i \le k'$. Here, $P_l[i][j]$ denotes the $j$-th path from $s$ to $G[i]$ labelled $Q[L \dd M]$, and $P_r[i][j]$ denotes the $j$-th path from $G[i]$ to $t$ labelled $Q[M+1 \dd R]$. In this case, we also maintain the indices $\Li, \Ri$ of the current paths in $P_l[i_G]$ and $P_r[i_G]$, respectively.
    \end{itemize}
\end{enumerate}

We start by showing how to modify the middle layer classification described in \Cref{sec:smallspace} to partition the states into groups,
and then we describe the nested loop simulation.

\paragraph{Middle layer classification and greedy grouping.}
We adapt the middle layer classification from the previous section by batching together states with respect to the trade-off parameter
$\tau$. Let $M = \lfloor (L+R)/2 \rfloor$ denote the index of the middle layer for the current instance.

To identify the active set $\mathcal{M}$ consisting of states $p$ that admit at least one $s$-$p$ path labelled $Q[L \dd M]$ and at least one $p$-$t$ path labelled $Q[M+1 \dd R]$, we execute the path counting algorithm from \cref{lemma: path counting} with a threshold parameter $\tau$ in forward and backward passes, as in \Cref{sec:smallspace}. For every state $p \in V$, this yields the number of $s$-$p$ paths labelled $Q[L \dd M]$, denoted $\mathcal{L}_p$, and the number of $p$-$t$ paths labelled $Q[M+1 \dd R]$, denoted $\mathcal{R}_p$, both capped to $\{0, \dots, \tau, \tau + 1\}$, where $\tau+1$ indicates that the exact count exceeded $\tau$. Any state $p$ with $\mathcal{L}_p = 0$ or $\mathcal{R}_p = 0$ cannot lie on an $s$-$t$ path and is immediately discarded.

The remaining states are stored in $\mathcal{M}$. For each such state $p$, we consider the following cases:
\begin{description}
    \item[\textbf{Case 1: Heavy states ($\mathcal{L}_p > \tau \text{ or }\mathcal{R}_p > \tau$)}.]
    At least one side is heavy. We have enough time to construct the recursive children structures for both subproblems. We set the group type to \texttt{heavy}  and create recursive structures on both sides via \textsc{Construct}.

    \item[\textbf{Case 2: Light states ($\mathcal{L}_p \le \tau \text{ and } \mathcal{R}_p \le \tau$)}.]
    Both sides contain at most $\tau$ paths. We set the group type as \texttt{light} and form the group $G$ by adding the subsequent light states until the total number of paths on either side exceeds $\tau$. That is, we stop before a heavy state, after exhausting all of $\mathcal{M}$, or after exceeding the threshold on one of the sides.
    The obtained set of states is then passed to the procedure from \Cref{lemma: path enumeration black box} twice to obtain the paths from $s$ to the states in the group and from the states in the group to $t$, respectively. We store them as an array of path arrays $P_l, P_r$, where $P_l[i]$ and $P_r[i]$ are arrays of all $s$-$G[i]$ and $G[i]$-$t$ paths, respectively.
\end{description}


In summary, each group either consists of a single heavy state, or multiple light states with the total number of paths on each side not exceeding $2\tau$. Once the group has been determined, the temporary list of states $\mathcal{M}$ is discarded.

\paragraph{Nested loop simulation.}
The \textsc{Next}() procedure simulates a double nested loop execution to enumerate all distinct paths passing through the middle layer $M$. For a fixed state $p$, two nested loops iterate over the Cartesian product of all $s$-$p$ prefix paths with all $p$-$t$ suffix paths. The outermost loop iterates over the states of $\mathcal{M}$, advancing either to the next state within the current group consisting of light states or to the next group when the current one has been fully processed.

The order of the two loops iterating over the paths is determined by the number of paths generated by the corresponding subproblems. We again assign the subproblem with fewer solutions to the outer loop and the other subproblem to the inner loop, with ties resolved arbitrarily. Recall that numbers exceeding $\tau$ are capped to $\tau+1$, but as we will see in the analysis an exact comparison is only necessary when one side has $\leq \tau$ solutions and the other has $>\tau$ solutions, which can be detected by comparing the capped numbers.

Implementation of the loops over the paths depends on the type stored in $\flagbit$. If set to \texttt{light}, \textsc{Next}() iterates over every combination of paths stored on the lists $P_l[i]$ and $P_r[i]$.  Once every such combination has been considered, it advances to the next state within  $G$ using $i_G$ (and also updates $i_\mathcal{M}$), resets the progress counters $\Li, \Ri$, and writes the first path of the current active state into the global vector $\pi$. If set to \texttt{heavy}, where $G = \{p\}$, enumerating the paths is delegated to the child structures via recursive \textsc{Next}() calls. In this case, the procedure first invokes \textsc{Next}() on the inner structure and returns success if a new path is obtained; if the inner structure returns failure, it attempts to advance the outer structure, resetting the inner structure by calling \textsc{Destroy}() followed by \textsc{Construct}() upon success.

When all paths for the current group $G$ are exhausted, either after completing the last state in a light group or when both child structures return failure in the heavy case, \textsc{Next}() destroys both child structures and advances $i_\mathcal{M}$. It then constructs the next group, initialises the corresponding child structures accordingly, and outputs its first combined path. If no further middle states remain to form a new group, \textsc{Next}() returns failure.

It is straightforward to see that a single call to \textsc{Construct}() followed by repeated calls to \textsc{Next}() enumerates all valid parsings of $Q$ matching $R$. We now proceed to analyse the time complexity of the algorithm.

\subsection{Complexity Analysis}

The analysis proceeds by induction on $\ell$ as in \Cref{subs: small case analysis}, but with more technicalities (for example, we cannot assume that $\occ \geq \tau$, and so need a stronger inductive hypothesis).
Consider a recursive subproblem of enumeration with a string of length $\ell$ that admits $\occ$ paths, regular expression of size $m$, and threshold $\tau$. We show in \Cref{sec:tradeoff analysis} that the total time of outputting these paths, denoted $T(\occ, \ell)$, satisfies:
\[T(\occ, \ell) \leq \ell m\left(c\frac{\occ}{\tau} + d\right) + \ell\cdot \occ,\]
for some constants $c,d>0$. This proves that the complexity of our algorithm is $\Oh(nm +\occ(nm/\tau + n))$. For $\tau \leq m$, this is $\Oh(nm+\occ\cdot nm/\tau)$
as required.

\section{Amortised Algorithm}
\label{sec:amortised}

In this section, our goal is to obtain an algorithm that, for every $\occ'=1,\dots,\occ$,
outputs the first $\occ'$ parsings in $\Oh(nm+\occ'\cdot nm/\tau)$ time given by the main theorem:
\Amortised*
This does not hold for the algorithm from the previous section, as the time to report the very first solution
might even be $\Theta(nm\log n)$.

We modify the algorithm from the previous section as follows. Say $\alpha$ and $\beta$ are the left and right side counts. When considering the group $G_{i}$, where $\beta > \tau$
(the other case is symmetric), instead of immediately recursing to report all paths from the left side we first apply
\Cref{lemma: parsing} to obtain and store one such path. Then, only when another path from the left side is needed
we actually recurse, and for each obtained path we check if it is the same as the stored first path. If so, it is ignored.
The additional time needed to apply \Cref{lemma: parsing} is hidden in the recomputation time.
In \Cref{sec:amortised analysis}, we establish that after such modification we obtain the claimed amortised complexity.


\bibliographystyle{alpha}
\bibliography{bibliography}

\appendix

\section{Tools}\label{sec:deferred-proofs}

In most of the proofs in this section, we will work with parse trees (see \Cref{fig:parse-tree}). The parse tree of the regular expression $R$ is a rooted binary tree, given by the recursive definition of $R$. The leaves of the tree are labelled by characters of $\Sigma$ in $R$, and the inner nodes correspond to concatenation, union, and star. We refer to these as $\odot$-, $|$-, and $*$-nodes. For any two nodes $u$ and $v$ in the tree, we say $u$ is an \emph{ancestor} of $v$, denoted $u \preceq v$, if $v$ lies in the subtree of $u$; if additionally $u \neq v$, then $u$ is a \emph{proper ancestor} of $v$, denoted $u \prec v$. A subtree rooted in node $u$ of the parse tree of $R$ is denoted $R_u$. As subtrees and subexpressions are denoted by the same symbols, we overload the notation $R_u$: the query $Q \in R_u$ asks whether string $Q$ is generated by the subexpression corresponding to the subtree rooted at $u$, whereas $v \in R_u$ asks whether node $v$ lies in the subtree rooted at $u$. The meaning will be clear from whether the element is a node or a string, though we clarify the context when necessary.
The \emph{lowest common ancestor} of nodes $u$ and $v$ is denoted by $\lca(u, v)$, and is defined as the unique node in the tree that is an ancestor of both $u$ and $v$, but no other node in its subtree is an ancestor of $u$ and $v$.

\begin{figure}[htbp]
    \centering
    \begin{minipage}[c]{0.38\textwidth}
    \centering
    \begin{forest}
      for tree={
        circle,
        draw,
        inner sep=0.5pt,
        minimum size=11pt,
        font=\footnotesize,
        s sep=12pt,
        l sep=20pt,
        math content,
        if n children=0{
          fill=white,
        }{
          fill=white,
        }
      },
      /tikz/every label/.style={font=\tiny, inner sep=1.5pt} 
      [\odot, label=below:$v_1$
        [\odot, label=below:$v_2$
          [*, label=below right:$v_4$
            [|, label=below right:$v_7$
              [\texttt{a}, label=below:$p_1$] 
              [\texttt{b}, label=below:$p_2$]
            ]
          ]
          [*, label=below right:$v_5$
            [\odot, label=below right:$v_8$
                [\texttt{a}, label=below:$p_3$]
                [\odot, label=below right:$v_{11}$
                    [\texttt{b}, label=below:$p_4$]
                    [\texttt{a}, label=below:$p_5$]
                ]
            ]
          ]
        ]
        [\odot, label=below right:$v_3$
          [|, label=below right:$v_6$
            [*, label=below right:$v_9$
                [\texttt{c}, label=below:$p_6$]
            ]
            [*, label=below right:$v_{10}$
                [\odot, label=below right:$v_{12}$
                    [\texttt{c}, label=below:$p_7$]
                    [\texttt{a}, label=below:$p_8$]
                ]
            ]
          ]
          [\texttt{a}, label=below:$p_9$]
        ]
      ]
    \end{forest}
  \end{minipage}%
  \hfill
  \begin{minipage}[c]{0.62\textwidth}
    \centering
    \scriptsize                    
    \setlength{\tabcolsep}{1.8pt}   
    \begin{tabular}{|c|c|c|c|c|}
      \hline
      $p$ & $\fext(p)$ & $\fext^*(p)$ & $\lext(p)$ & $\lext^*(p)$ \\ 
      \hline\hline
      $p_1$ & $\{v_7, v_4, v_2, v_1\}$ & $\{v_7, v_4\}$ & $\{v_7, v_4, v_2\}$ & $\{v_7, v_4\}$ \\ \hline
      $p_2$ & $\{v_7, v_4, v_2, v_1\}$ & $\{v_7, v_4\}$ & $\{v_7, v_4, v_2\}$ & $\{v_7, v_4\}$ \\ \hline
      $p_3$ & $\{v_8, v_5, v_2, v_1\}$ & $\{v_8, v_5\}$ & $-$ & $-$ \\ \hline
      $p_4$ & $\{v_{11}\}$ & $-$ & $-$ & $-$ \\ \hline
      $p_5$ & $-$ & $-$ & $\{v_{11}, v_8, v_5, v_2\}$ & $\{v_{11}, v_8, v_5\}$ \\ \hline
      $p_6$ & $\{v_9, v_6, v_3, v_1\}$ & $\{v_9\}$ & $\{v_9, v_6\}$ & $\{v_9\}$ \\ \hline
      $p_7$ & $\{v_{12}, v_{10}, v_6, v_3, v_1\}$ & $\{v_{12}, v_{10}\}$ & $-$ & $-$ \\ \hline
      $p_8$ & $-$ & $-$ & $\{v_{12}, v_{10}, v_6\}$ & $\{v_{12}, v_{10}\}$ \\ \hline
      $p_9$ & $\{v_3, v_1\}$ & $-$ & $\{v_3, v_1\}$ & $-$ \\ \hline
    \end{tabular}
  \end{minipage}
    \caption{The parse tree for the expression $(\texttt{a}|\texttt{b})^*(\texttt{aba})^*(\texttt{c}^*|(\texttt{ca})^*)\texttt{a}$, and the sets $\fext$, $\fext^*$, $\lext$, $\lext^*$ corresponding to the leaves (with leaves themselves omitted in the sets).}
    \label{fig:parse-tree}
\end{figure}

We use the notation given by Bille and Gørtz~\cite{DBLP:conf/soda/BilleG24} to define nodes in the parse tree for which leaf $p$ appears in the corresponding $\first$ and $\last$ sets, respectively  (recall that, for an expression $R$, $\first(R)$ and $\last(R)$ consist of positions in $R$ matching, for some string from $L(R)$, its first and last character, respectively). Specifically, \emph{first extent} and \emph{last extent} of a position $p$ are defined as sets of nodes in $R$ given by $\fext(p) =\{v \mid p \in \first(v)\}$ and $\lext(p) = \{v \mid p \in \last(v)\}$. Furthermore, for a set of positions $P$, we write $\fext(P) = \bigcup_{p \in P} \fext(p)$ and $\lext(P) = \bigcup_{p \in P} \lext(p)$. 

The first sets and the last sets, respectively, form a laminar family. That is, for any two nodes in the parse tree, their first sets, respectively, last sets, are either disjoint or one is contained in the other. That implies that the set of nodes in $\fext(p)$, respectively, $\lext(p)$, forms a path from position $p$ to an ancestor of $p$.

\begin{restatable}[\protect{\cite[Lemma 4]{DBLP:conf/soda/BilleG24}}]{lemma}{pathextent}
\label{lem:pathextent}
Let $p$ be a position in a regular expression $R$ and let $v$ and $u$ be nodes in $R$ such that $u \preceq v \preceq p$. If $u\in\fext(p)$, then $v\in\fext(p)$ and if $u\in\lext(p)$, then $v\in\lext(p)$.
\end{restatable}

We additionally define $\lext^*$ and $\fext^*$, which restrict the corresponding extents to nodes that lie on the path from $p$ up to the highest $\ast$-node encountered in the extent. Formally,
\begin{align*}
    \lext^\ast(p) &= \{v \in \lext(p) \mid \exists u\in \lext(p).
    \; u \preceq v \text{ and } u \text{ is a $\ast$-node}\},\\
    \fext^\ast(p) &= \{v \in \fext(p) \mid \exists u\in \fext(p).
    \; u \preceq v \text{ and } u \text{ is a $\ast$-node}\}.
\end{align*}
See \Cref{fig:parse-tree} for an example of a parse tree of a regular expression, and the sets $\fext$, $\lext$, $\fext^*$, and $\lext^*$ of positions in the expression.

Because each of these sets is a restriction of the corresponding full extent, it also forms a contiguous path from $p$ upward toward the root, terminating at the highest $\ast$-node in the extent. By $\parent^*(v)$ we denote the lowest ancestor of $v$ that is a $\ast$-node.
  
\begin{restatable}[\protect{\cite[Lemma 5]{DBLP:conf/soda/BilleG24}}]{lemma}{laminarity}
\label{lem:laminarity}     \label{lemma: parse tree structure}
    Let $p \in \Pos$ and $q \in \Pos_{\alpha}$ and $v = \lca(p, q)$. Then $q \in \delta(p, \alpha)$ iff either
    \begin{enumerate}[label=(\roman*)]
        \item $v$ is a $\odot$-node, $\lchild(v) \in \lext(p)$, and $\rchild(v) \in \fext(q) $, or
        \item $\parent^*(v) \in \lext(p) \cap \fext(q)$.
    \end{enumerate}
\end{restatable}

The second condition can be restated in terms of $\lext^*$ and $\fext^*$:

\begin{claim}
\label{claim: lemma reformulation}
Let $p\in \Pos$, $q\in \Pos_\alpha$, and $v = \lca(p,q)$. Then
\[
\parent^*(v) \in \lext(p) \cap \fext(q) \quad\iff\quad
v \in \lext^*(p) \cap \fext^*(q).
\]
\end{claim}

\begin{proof}
The vertices in the intersection $\lext(p) \cap \fext(q)$ form a path in the tree, with the lowest state $v$. Consider two cases:
\begin{itemize}
    \item If $\parent^*(v) \in \lext(p) \cap \fext(q)$, then it must also hold that $\parent^*(v) \in \lext^*(p) \cap \fext^*(q)$, because the pruning does not remove any $\ast$-nodes from the original path extents. Since $\parent^*(v)$ is an ancestor of $v$, we have that $v \in \lext^*(p) \cap \fext^*(q)$ as well.
    \item Otherwise, if $\parent^*(v) \notin \lext(p) \cap \fext(q)$, there is no $\ast$-node present within the intersection segment. Consequently, in the extents pruned to the highest $*$-nodes, we pruned the entire shared part of the extents, resulting in $\lext^*(p) \cap \fext^*(q)$ being empty. It follows that $v \notin \lext^*(p) \cap \fext^*(q)$.
\end{itemize}
See \Cref{example2} for an illustration of the pruned extents and the shared paths.
\end{proof}

\begin{figure}[ht!]
    \centering
    \begin{tikzpicture}[
    scale=1.4,
    every node/.style={font=\small},
    ast/.style={draw=none, inner sep=1pt}
]

\begin{scope}

\node (v1) at (0,0) {$v$};
\node[below left=1cm and 1cm of v1] (p1) {$p$};
\node[below right=1cm and 1cm of v1] (q1) {$q$};

\draw[blue] (v1) -- (q1);

\draw[red] (v1) -- (p1);

\draw[red] (-0.03,0.2) -- (-0.03,0.9);
\draw[red] (-0.03,1.1) -- (-0.03,2.4);
\draw[red] (-0.03,2.6) -- (-0.03,3.9);
\draw[red] (-0.03,4.1) -- (-0.03,4.9);

\draw[blue] (0.03,0.2) -- (0.03,0.9);
\draw[blue] (0.03,1.1) -- (0.03,2.4);
\draw[blue] (0.03,2.6) -- (0.03,3.7);

\node (s11) at (0,1.0) {$\ast$};
\node (s12) at (0,2.5) {$\ast$};
\node (s13) at (0,4.0) {$\ast$};

\node[left=2mm] at (s11) {$\parent^*(v)$};

\draw[decorate,
      decoration={brace, amplitude=6pt, mirror}]
(0.3,-0.1) -- (0.3,3.7);

\end{scope}
\begin{scope}[xshift=5cm]

\node (v1) at (0,0) {$v$};
\node[below left=1cm and 1cm of v1] (p1) {$p$};
\node[below right=1cm and 1cm of v1] (q1) {$q$};

\draw[blue] (v1) -- (q1);

\draw[red] (v1) -- (p1);

\draw[red] (-0.03,0.2) -- (-0.03,0.9);
\draw[red] (-0.03,1.1) -- (-0.03,2.4);
\draw[red] (-0.03,2.6) -- (-0.03,3.9);
\draw[red, dotted] (-0.03,4.1) -- (-0.03,4.9);

\draw[blue] (0.03,0.2) -- (0.03,0.9);
\draw[blue] (0.03,1.1) -- (0.03,2.4);
\draw[blue, dotted] (0.03,2.6) -- (0.03,3.7);

\node (s11) at (0,1.0) {$\ast$};
\node (s12) at (0,2.5) {$\ast$};
\node (s13) at (0,4.0) {$\ast$};

\draw[decorate,
      decoration={brace, amplitude=6pt, mirror}]
(0.3,-0.1) -- (0.3,2.6);

\end{scope}

\end{tikzpicture}
    \caption{Left: Visual representation of the path extents for leaves $p$ and $q$ as described in \Cref{lemma: parse tree structure}, where $\lext(p)$ is highlighted in red and $\fext(q)$ in blue. The lowest common ancestor is denoted by $v = \lca(p, q)$. The shared subpath defined by the intersection $\lext(p) \cap \fext(q)$ is indicated by a brace. Right: The corresponding modified path extents $\lext^*(p)$ (solid red line) and $\fext^*(q)$ (solid blue line). The dotted segments illustrate the pruned or truncated portions removed from the original extents. The resulting restricted intersection path $\lext^*(p) \cap \fext^*(q)$ is marked by a brace.}
    \label{example2}
\end{figure}

The tools described in the rest of this section are mainly applied to the regular expression interpreted in terms of the position automaton, i.e., there is an added starting state $0$ corresponding to no position of the actual expression. We account for this state by looking at the properties it should satisfy. The starting state $0$ is an added dummy state that reaches the root of the parse tree with its $\lext$; it should allow for immediate $\varepsilon$-transitions to all positions that can be the starting positions of the string generated by the regular expression, meaning we want transitions to all states that reach the root with their $\fext$. Thus, when asked for the set of transitions from $0$, we consider state $0$ to be connected directly to the root and return all states that reach the root with their $\fext$.

\subsection{Transition Oracle}
\label{subs: transition oracle}
The goal of this section is to implement a data structure described by the following lemma:
\blackboxtransitionfunction*

\paragraph{Data structure.}
The data structure is a specialisation of the one in \cite[Section 5]{DBLP:conf/soda/BilleG24}. Instead of supporting arbitrary state sets, our structure is built for a fixed character $\alpha$ and answers only single-state queries. The only possible target leaves are those in $\Pos_\alpha$, and we build $\mathcal{D}_\alpha$ so that it returns $\delta(p,\alpha)$ in $\Oh(|\delta(p,\alpha)| + 1)$ time.
We construct the structure on the parse tree of $R$, where leaves correspond to positions. We mark inner nodes that follow some conditions; roughly the ones whose subtrees contain leaves labelled with $\alpha$. These marked nodes are called \emph{transition nodes}. To ensure that the complexity depends on the size of the output, we install \emph{shortcut pointers} between transition nodes. These shortcuts let queries traverse the tree in jumps. Queries traverse only transition nodes and their shortcuts, so the work done at a node is amortised by the outputs produced from its subtree.

We define three types of \emph{transition nodes} and their corresponding \emph{shortcut pointers} that match the cases given by \Cref{lemma: parse tree structure}, starting with case \emph{(i)}:

\begin{definition}[$\odot$-transition node]
An internal $\odot$-node $v$ is a $\odot$\emph{-transition node} if its right subtree contains at least one position $q\in \Pos_\alpha$ such that $\rchild(v) \in \fext(q)$.
\end{definition}

\begin{definition}[$\odot$-transition shortcut]
For any node $v$, the shortcut pointer $\onext(v)$ points to the closest $\odot$-transition node $u$ that is a proper ancestor of $v$ and $v\in R_{\lchild(u)}$, or is set to \textsf{null} otherwise. 
\end{definition}

These transition nodes mark the $\odot$-nodes such that branching to the right subtree of this node will result in at least one additional node being output. The second case of \Cref{lemma: parse tree structure} corresponds to propagation through a $\ast$-node. For any $p\in \Pos$ and $q\in \Pos_\alpha$ with $v := \lca(p, q)$, the condition, together with \Cref{claim: lemma reformulation} can be stated as two disjoint cases: either $p \in R_{\lchild(v)}$ and $q \in R_{\rchild(v)}$ with $v \in \lext^*(p) \cap \fext^*(q)$, or symmetrically $p \in R_{\rchild(v)}$ and $q \in R_{\lchild(v)}$ with $v \in \lext^*(p) \cap \fext^*(q)$. We mark nodes whose right subtree contains such a $q$ as \emph{$\ast$-right transition nodes}, and nodes whose left subtree contains such a $q$ as \emph{$\ast$-left transition nodes}.

\begin{definition}[$\ast$-transition node]
An internal node $v$ is a $\ast$\emph{-right transition node} ($\ast$\emph{-left transition node}) if its right (left) subtree contains at least one position $q\in \Pos_\alpha$ with $\parent^\ast(v) \in \fext^\ast(q)$.
\end{definition}

\begin{definition}[$\ast$-transition shortcut]
For any node $v$, the shortcut pointer $\anextr(v)$ ($\anextl(v)$) points to the closest $\ast$-right ($\ast$-left) transition node $u$ such that $v \in R_{\lchild(u)}$ ($v \in R_{\rchild(u)}$), or is set to \textsf{null} if no such node exists.
\end{definition}

Each internal node $v$ stores the following fields:
\begin{itemize}
    \item its left child $\lchild(v)$, right child $\rchild(v)$,
    \item $\parent(v)$ pointer,
    \item $\depth(v)$,
    \item the contiguous range of leaf descendants covered by its subtree $[l_v, r_v]$, and
    \item three transition shortcut pointers, $\onext(v)$, $\anextr(v)$ and $\anextl(v)$.
\end{itemize}
We also store:
\begin{itemize}
    \item $D_\alpha$ and $D^\ast_\alpha$, where $D_\alpha[i]$ denotes the depth of the highest node in $\fext(i)$ if $i \in \Pos_\alpha$, and $\infty$ otherwise, and $D^\ast_\alpha[i]$ denotes the depth of the highest node in $\fext^\ast(i)$ if $i \in \Pos_\alpha$, and $\infty$ otherwise,
    \item arrays $H_F$ and $H_L$, where $H_F[i]$ stores the highest node in $\fext(i)$ and $H_L[i]$ stores the highest node in $\lext(i)$, and $H^*_F$ and $H^*_L$, where $H^*_F[i]$ stores the highest node in $\fext^*(i)$ and $H^*_L[i]$ stores the highest node in $\lext^*(i)$,
    \item an output array $A[0 \dd m]$, initialised to zero.
\end{itemize}

Moreover, we need the following result on 3-sided range reporting. The result is folklore, see e.g.~\cite{DBLP:conf/soda/Muthukrishnan02}, but we provide a proof for completeness.

\begin{lemma}\label{lemma: RMQ}
    Given an array $A$ of $n$ integers, we can construct in $\Oh(n)$ time and space a data structure that, given indices $L, R \in \{1, \dots, n\}$ and a threshold $d$, returns the set $A_{\leq d} := \{i \mid L \leq i \leq R \text{ and } A[i] \leq d\}$ in $\Oh(1 + |A_{\le d}|)$ time.
\end{lemma}

\begin{proof}
  We construct in $\Oh(n)$ time and space a range minimum query (RMQ) data structure over $A$, using e.g.~\cite{DBLP:conf/cpm/FischerH06}. Given any range $[L', R']$, this structure returns an index $i \in \{L', \dots, R'\}$ minimising $A[i]$ in $\Oh(1)$ time.

    To report $A_{\leq d}$ for a query $(L, R, d)$, we execute a recursive procedure initialised with the range $[L', R'] = [L, R]$: query the RMQ structure on $A[L' \dd R']$ to obtain an index $i = \arg\min_{j \in [L', R']} A[j]$. If $A[i] > d$, then all elements in $A[L' \dd R']$ exceed $d$, so we end the search in this range. We call this step a \emph{failure}. Otherwise, we add $i$ to $A_{\leq d}$ and recursively process the two ranges $A[L' \dd i-1]$ and $A[i+1 \dd R']$; this is a \emph{successful} step.

    To bound the time complexity, each recursive successful step that reports an index $i \in A_{\leq d}$ takes $\Oh(1)$ time. A failure also takes $\Oh(1)$ time and terminates a branch. Since each failure can be charged either to the parent node that spawned it or to the initial query call, the total number of RMQ queries performed is bounded by $\Oh(1 + |A_{\leq d}|)$. Thus, the total query time is $\Oh(1 + |A_{\le d}|)$.
\end{proof}

\paragraph{Preprocessing.}
We compute the range of positions that are descendants of $v$, the depth of $v$, and prepare $D_\alpha$, $D^*_\alpha$, $H_F$, $H_L$, $H^*_F$, and $H^*_L$ in a linear traversal. To compute $H_F[u]$, for each $u \in R$ we first check whether $\varepsilon \in R_u$ (that is, if $R_u$ generated an empty string) by a bottom-up traversal in linear time. The propagation is as follows:
\begin{itemize}[label={$-$}]
    \item if $u$ is a $\ast$-node or a leaf labelled with $\varepsilon$, then $\varepsilon \in R_u$,
    \item if $u$ is a $|$-node and either $\varepsilon \in R_{\lchild(u)}$ or $\varepsilon \in R_{\rchild(u)}$, then $\varepsilon \in R_u$;
    \item if $u$ is a $\odot$-node, $\varepsilon \in R_{\lchild(u)}$, and $\varepsilon \in R_{\rchild(u)}$, then $\varepsilon \in R_u$.
\end{itemize}
otherwise $\varepsilon \notin R_u$. Then we compute the highest nodes for all $u \in R$ by applying the following rules in a top-down traversal. For the root node $r$, $H_F[r] = r$. Let $v := \parent(u)$. 
\[
H_F[u] =
\begin{cases}
u, & \text{if $u$ is a right child of $v$, $v$ is a $\odot$-node, and $\varepsilon \notin R_{\lchild(v)}$},\\
H_F[v], & \text{otherwise.}
\end{cases}
\]
Similarly, we compute the array $H_L$. We use the array $H_F$ and the precomputed depths of internal nodes to prepare $D_\alpha$.
A slightly modified version computes $H_F^*[u]$ (and $D^\ast_\alpha$) as follows. The root node $r$ gets \[H_F^*[r] = \begin{cases} r, & \text{if $r$ is a $*$-node}\\
    \mathsf{null}, & \text{otherwise}.\end{cases}\]
Let $v := \parent(u)$.
\[
H_F^{*}[u] =
\begin{cases}
u, & \text{if $u$ is a right child of $v$, $v$ is a $\odot$-node, $\varepsilon \notin R_{\lchild(v)}$, and $u$ is a $\ast$-node}\\
\mathsf{null}, & \text{if $u$ is a right child of $v$, $v$ is a $\odot$-node, $\varepsilon \notin R_{\lchild(v)}$, and $u$ is not a $\ast$-node}\\
u, & \text{if $u$ is a $*$-node, and $H_F^*[v] = \mathsf{null}$}\\
H_F^{*}[v], & \text{otherwise.}
\end{cases}
\]
Similarly, we compute the array $H_{L}^{*}$.

Recall that an internal $\odot$-node $v$ is a $\odot$-transition node if its right subtree contains at least one target position $q \in \Pos_\alpha$ such that $\rchild(v) \in \fext(q)$. Because $\fext(q)$ forms a contiguous path from the leaf $q$ up toward the root, the condition $\rchild(v) \in \fext(q)$ is equivalent to stating that the highest ancestor in $\fext(q)$ has depth less than or equal to $\depth(\rchild(v))$. A node $v$ is a $\ast$-right transition node if its right subtree contains at least one $q \in \Pos_\alpha$ with $\parent^*(v) \in \fext^*(q)$. As all nodes in $\fext^*(q)$ lie on the contiguous path from $q$ to some ancestor, $\parent^*(v) \in \fext^*(q)$ is equivalent to stating that the highest ancestor in $\fext^*(q)$ has depth less than or equal to $\depth(\parent^*(v))$.

We compute these span-minima $D_\alpha[l_v, r_v]$ for all $v$ in a bottom-up pass: for each internal node, take the minimum of the children's span-minima (for leaves, use $D_\alpha[i]$). Mark $\odot$-transition nodes where the corresponding span-minimum condition holds: $\odot$-node $v$ is marked if $D_\alpha[l_{\rchild(v)}, r_{\rchild(v)}] \leq \depth(\rchild(v)) $. In the same way, we compute $D^*_\alpha[l_v, r_v]$ for all $v$ and mark $\ast$-right and $\ast$-left transition nodes with the conditions: $v$ is marked with the $\ast$-right marker if $D^*_\alpha[l_{\rchild(v)}, r_{\rchild(v)}] \leq \depth(\parent^*(v))$, and with the $\ast$-left marker if $D^*_\alpha[l_{\lchild(v)}, r_{\lchild(v)}] \leq \depth(\parent^*(v))$.

\paragraph{Query.}
When the structure is queried for the $i$-th time, with state $p$, it follows the path of $\lext(p)$ toward the root. Using the precomputed shortcuts, the traversal visits only the transition nodes. At each transition node the structure finds all the leaves labelled with $\alpha$ in the right subtree (or left, depending on the type of the transition node) using \Cref{lemma: RMQ}.

We start with $v \gets p$, and while $\onext(v) \neq \mathsf{null}$ and $\depth(\onext(v)) \geq \depth(H_L[p]) - 1$ we jump by setting $v \gets \onext(v)$. For each node we jump to we query the data structure given by \Cref{lemma: RMQ} on $D_\alpha$ with the current node's right subtree's range $[l_{\rchild(v)}, r_{\rchild(v)}]$, and value $\depth(\rchild(v))$, getting all the target leaves.
Procedures for $\ast$-transition nodes are almost identical, but they use \Cref{lemma: RMQ} with $D^\ast_\alpha$, and instead of comparing $\depth(\rchild(v))$ we compare with $\depth(\parent^*(v))$. 

As the conditions given by \Cref{lemma: parse tree structure} are not necessarily disjoint, we avoid outputting the same leaf by using a global query counter $i$ and a \emph{timestamp array} $A$. When a leaf $q$ is retrieved, we report it and set $A[q] \gets i$ only if $A[q] < i$; if $A[q] = i$, it was already reported during the current query and is skipped.

Due to the time guarantees given by \Cref{lemma: RMQ} (the lemma being called for each marked node we jump to), and that each leaf is retrieved $\Oh(1)$ times, we obtain the desired output sensitive cost $\Oh(|\delta(p,\alpha)| + 1)$.

\subsection{Counting}

The goal of this section is to implement the following procedure.
\blackboxcounting*

We define the algorithm that proceeds through $n$ steps corresponding to the characters of $Q$. Let $w_i(p)$ denote the number of distinct paths reaching state $p$ using the prefix $Q[1 \dd i]$. The weights are initialised to $w_0$ and updated via the following recurrence:
\begin{align*}
    w_0(p) &= \begin{cases} 1 & \text{if } p \in S \\ 0 & \text{otherwise} \end{cases} \\
    w_i(q) &= \sum_{p \in \delta^{-1}(q, Q[i])} w_{i-1}(p), \quad \text{for } 1 \leq i \leq n, \ q \in \Pos
\end{align*}

This single letter transition can be stated as the following lemma:

\begin{lemma}\label{lem: weighted transition}
    Given a regular expression $R$ of size $m$, a character $\alpha \in \Sigma$, a weighted source set $S$, a target set $T$, and a threshold parameter $\tau$, we can compute the updated weights $w'(q) = \sum_{s \in S \cap \delta^{-1}(q, \alpha)} w(s)$, capped at $\tau$, for all $q \in T$ in $\Oh(m)$ time and $\Oh(m)$ space.
\end{lemma}

Because the weights at level $i$ depend exclusively on the previous level $i-1$, we achieve $\Oh(n+m)$ space complexity by discarding weights from previous layers once the next layer is computed.

The following section is the proof of \Cref{lem: weighted transition}.

\paragraph{Single letter transition.}

The notation used in this section relies on the definitions introduced in \Cref{subs: transition oracle}, specifically the arrays $H_L$ and $H_L^*$ storing the highest node in $\lext$ and $\lext^*$ for each leaf $s$.

We use \Cref{lemma: parse tree structure} and \Cref{claim: lemma reformulation} to identify the lowest common ancestor of leaves $p$ and $q$ as a candidate node for $\alpha$-transition. These lca nodes aggregate the weights of source leaves $S$ that are later retrieved when considering target leaves $T$. In particular, each internal node aggregates the weights of all $p \in S$ located within its left and right subtrees that reach the node with their extents. To prevent double counting, which arises when a leaf $p$ satisfies multiple conditions simultaneously (i.e. condition \emph{(i)} of \Cref{lemma: parse tree structure} and the condition given by \Cref{claim: lemma reformulation}), we further restate the conditions as four disjoint cases
in the following claim:

\begin{claim}\label{claim: disjoint cases}
    Let $p \in \Pos$, $q \in \Pos_\alpha$ and $v = \lca(p, q)$. Then $q \in \delta(p, \alpha)$ iff either:
    \begin{enumerate}[label=(\roman*)]
        \item $v$ is a $\odot$-node and $\lchild(v) \in \lext(p)$ and $\rchild(v) \in \fext(q)$,
        \item $v$ is a $\odot$-node, $v \in \lext^*(p) \cap \fext^*(q)$, $p \in R_{\rchild(v)}$, and $q \in R_{\lchild(v)}$,
        \item $v$ is a $|$-node, $v \in \lext^*(p) \cap \fext^*(q)$, $p \in R_{\lchild(v)}$, and $q \in R_{\rchild(v)}$,
        \item $v$ is a $|$-node, $v \in \lext^*(p) \cap \fext^*(q)$, $p \in R_{\rchild(v)}$, and $q \in R_{\lchild(v)}$.
    \end{enumerate}
    Further, the above cases are pairwise disjoint.
\end{claim}

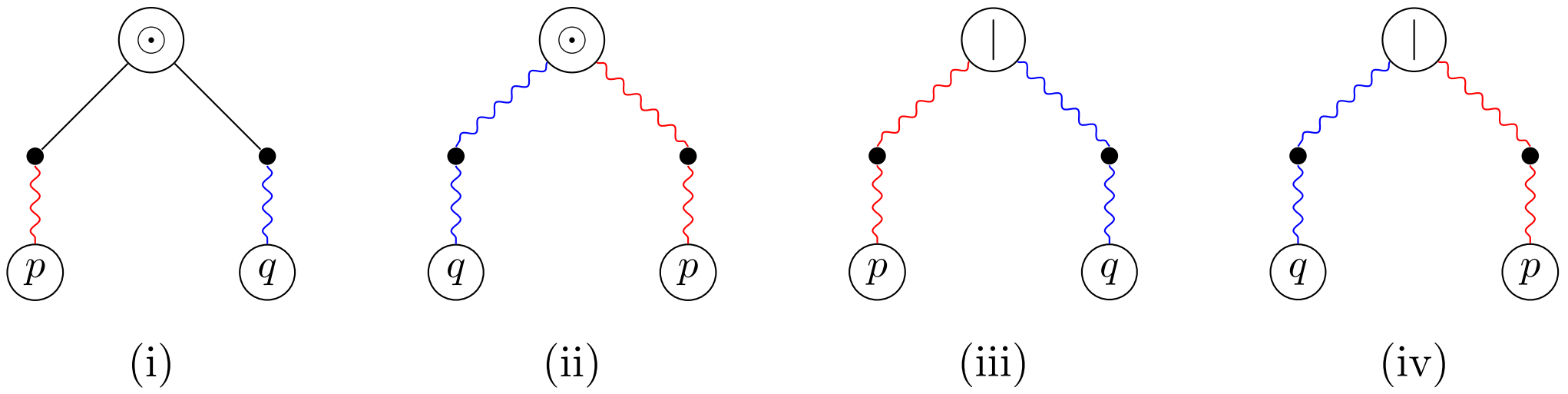
\begin{figure}[htbp]
    \centering
    \usetikzlibrary{shapes, snakes}

\tikzset{
    node_v/.style={draw, thin, circle, inner sep=2pt, font=\small},
    bullet/.style={circle, fill=black, inner sep=1.5pt},
    leaf/.style={draw, thin, circle, inner sep=2pt, font=\small},
    wavy/.style={decorate, decoration={snake, amplitude=.4mm, segment length=2mm}},
    straight/.style={-}
}

\begin{tikzpicture}[scale=1, baseline=(current bounding box.center)]
    \node[node_v] (v) at (0,1) {$\odot$};
    \node[bullet] (l) at (-1, 0) {};
    \node[bullet] (r) at (1, 0) {};
    \node[leaf] (p) at (-1,-1) {$p$};
    \node[leaf] (q) at (1,-1) {$q$};
    \draw (v) -- (l);
    \draw (v) -- (r);
    \draw (l) -- (-1, -0.7) [wavy, red] -- (p);
    \draw (r) -- (1,-0.7) [wavy, blue] -- (q);
    \node at (0,-1.8) {(i)};
\end{tikzpicture}
\hspace{25pt}
\begin{tikzpicture}[scale=1, baseline=(current bounding box.center)]
    \node[node_v] (v) at (0,1) {$\odot$};
    \node[bullet] (l) at (-1, 0) {};
    \node[bullet] (r) at (1, 0) {};
    \node[leaf] (p) at (-1,-1) {$q$};
    \node[leaf] (q) at (1,-1) {$p$};
    \draw (v) -- (-1, 0.1) [wavy, blue] -- (l);
    \draw (v) -- (1, 0.1) [wavy, red] -- (r);
    \draw (l) -- (-1, -0.7) [wavy, blue] -- (p);
    \draw (r) -- (1,-0.7) [wavy, red] -- (q);
    \node at (0,-1.8) {(ii)};
\end{tikzpicture}
\hspace{25pt}
\begin{tikzpicture}[scale=1, baseline=(current bounding box.center)]
    \node[node_v] (v) at (0,1) {$|$};
    \node[bullet] (l) at (-1, 0) {};
    \node[bullet] (r) at (1, 0) {};
    \node[leaf] (p) at (-1,-1) {$p$};
    \node[leaf] (q) at (1,-1) {$q$};
    \draw (v) -- (-1, 0.1) [wavy, red] -- (l);
    \draw (v) -- (1, 0.1) [wavy, blue] -- (r);
    \draw (l) -- (-1, -0.7) [wavy, red] -- (p);
    \draw (r) -- (1,-0.7) [wavy, blue] -- (q);
    \node at (0,-1.8) {(iii)};
\end{tikzpicture}
\hspace{25pt}
\begin{tikzpicture}[scale=1, baseline=(current bounding box.center)]
    \node[node_v] (v) at (0,1) {$|$};
    \node[bullet] (l) at (-1, 0) {};
    \node[bullet] (r) at (1, 0) {};
    \node[leaf] (p) at (-1,-1) {$q$};
    \node[leaf] (q) at (1,-1) {$p$};
    \draw (v) -- (-1, 0.1) [wavy, blue] -- (l);
    \draw (v) -- (1, 0.1) [wavy, red] -- (r);
    \draw (l) -- (-1, -0.7) [wavy, blue] -- (p);
    \draw (r) -- (1,-0.7) [wavy, red] -- (q);
    \node at (0,-1.8) {(iv)};
\end{tikzpicture}
    \caption{Visual representation of the four disjoint cases defined in \Cref{claim: disjoint cases}. The red wavy lines represent the extent of $p$ (specifically $\lext(p)$ in \emph{(i)} and $\lext^*(p)$ in \emph{(ii--iv)}), while the blue wavy lines represent the extent of $q$ (specifically $\fext(q)$ in \emph{(i)} and $\fext^*(q)$ in \emph{(ii--iv)}).}
\end{figure}
\begin{proof}
By \Cref{lemma: parse tree structure}, $q \in \delta(p, \alpha)$ iff condition \emph{(i)} of \Cref{lemma: parse tree structure} or the condition given by \Cref{claim: lemma reformulation} holds.
So, denoting  $v = \lca(p, q)$, we have $q \in \delta(p, \alpha)$ iff  $v$ is a $\odot$-node, $\lchild(v) \in \lext(p)$, and $\rchild(v) \in \fext(q) $
or $v \in \lext^*(p) \cap \fext^*(q)$. The former corresponds to case \emph{(i)}, while the latter corresponds to the redundant case
where
$v$ is a $\odot$-node, $v \in \lext^*(p) \cap \fext^*(q)$, $p \in R_{\lchild(v)}$, and $q \in R_{\rchild(v)}$, and cases
\emph{(ii)}, \emph{(iii)}, and \emph{(iv)}.
In the redundant case, case \emph{(i)} also applies, so there is no need to consider it.
The remaining cases can be directly verified to be pairwise disjoint.
\end{proof}

For internal node $v$ we define the following sets of leaves $S_1, S_2, S_3$, corresponding to the cases \emph{(i)}, \emph{(iii)}, and \emph{(ii, iv)} of \Cref{claim: disjoint cases}, respectively. Moreover, for a target leaf $q$ we define the sets of ancestors $A_1, A_2, A_3$ corresponding to the same cases, as follows:
\begin{center}
\begin{tabular}{l @{\quad} l}
    $S_1(v) := \{p \mid \lchild(v) \in \lext(p)\}$ & $A_1(q) := \{ v \mid  \rchild(v) \in \fext(q)\}$ \\
    $S_2(v) := \{p \mid p \in R_{\lchild(v)} \text{ and } v \in \lext^*(p)\}$ & $A_2(q) := \{ v \mid q \in R_{\rchild(v)} \text{ and } v \in \fext^*(q) \}$ \\
    $S_3(v) := \{p \mid p \in R_{\rchild(v)} \text{ and } v \in \lext^*(p)\}$ & $A_3(q) := \{ v \mid q \in R_{\lchild(v)} \text{ and } v \in \fext^*(q) \}$ \\
\end{tabular}
\end{center}

For each internal node $v$, we define the following intermediate weights:
\begin{align*}
    \lchild^\odot(v) &:= \begin{cases} \sum_{p \in S_1(v)} w(p) & \text{if } v \text{ is a } \odot\text{-node}, \\ 0 & \text{otherwise.} \end{cases} \\
    \lchild^*(v) &:= \begin{cases} \sum_{p \in S_2(v)} w(p) & \text{if } v \text{ is a } |\text{-node}, \\ 0 & \text{otherwise.} \end{cases} \\
    \rchild^*(v) &:= \begin{cases}\sum_{p \in S_3(v)} w(p) & \text{if } v \text{ is a } \{\odot, |\}\text{-node}, \\ 0 & \text{otherwise.} \end{cases}
\end{align*}

Then, the new weight $w'(q)$ for a leaf $q \in T$ is a sum of the three components:
\begin{align*}
    w'(q) 
    & = \sum_{v\in A_1(q)} \lchild^\odot(v) + \sum_{v\in A_2(q)} \lchild^*(v) + \sum_{v\in A_3(q)} \rchild^*(v)
\end{align*}

Each sum can be reformulated using the following root-to-node sums, defined as:
\begin{align*}
    \lsum^\odot(v) &:= \sum_{\substack{u: u \preceq v \\v \in R_{\rchild(u)}}} \lchild^\odot(u)\\
    \lsum^*(v) &:= \sum_{\substack{u: u \preceq v \\ v \in R_{\rchild(u)}}} \lchild^*(u)\\
    \rsum^*(v) &:= \sum_{\substack{u: u \preceq v \\ v \in R_{\lchild(u)}}} \rchild^*(u)
\end{align*}
We notice that to obtain the first sum component we can subtract the root-to-$v$ sum from root-to-$q$ sum, where $v$ is the parent of the highest node in $\fext(q)$, and similarly with the other two cases. Formally, for a target node $q$ with $v :=$ parent of the highest node in $\fext(q)$ and $v^* :=$ parent of the highest node in $\fext^*(v)$ (or \emph{null} value with weight $0$ if the highest node is the root):
\begin{align}
    \sum_{v\in A_1(q)} \lchild^\odot(v) &= \lsum^\odot(q) - \lsum^\odot(v) \nonumber \\
    \sum_{v\in A_2(q)} \lchild^*(v) &= \lsum^*(q) - \lsum^*(v)\nonumber \\
    \sum_{v\in A_3(q)} \rchild^*(v) &= \rsum^*(q) - \rsum^*(v)
    \label{eq: sums}
\end{align}

The procedure is organised into four steps:
\begin{enumerate}
    \item for each $p \in S$, we first decorate the leaves with $+w(p)$, and some internal nodes, specifically the highest nodes in $\lext(p)$ and $\lext^*(p)$, with $-w(p)$;
    \item we run bottom-up traversals of the parse tree calculating $\lchild^\odot(v)$, $\lchild^*(v)$ and $\rchild^*(v)$ for all nodes $v$;
    \item we run top-down traversals adding the scores to get $\lsum^\odot(v)$, $\lsum^*(v)$ and $\rsum^*(v)$ for all nodes $v$;
    \item we obtain the new weight $w'(q)$ for all $q \in T$ by subtracting the previously accumulated weights.
\end{enumerate}

Note that the accumulated weights may exceed the threshold $\tau$. To handle this without loss of information, we store an additional bit for each node $u$ indicating whether its contribution (for $\lchild^\odot(u), \lchild^*(u)$, and $\rchild^*(u)$) exceeds $\tau$. The scores are then capped at $\tau$. During the top-down traversal, we propagate a path-sum of these bits, allowing us to compute for any node the number of ancestors on the path from the root whose contribution exceeded $\tau$. 

For a target leaf $q$ and its ancestor $v$, we calculate the number of such nodes on the path $v \to q$ by subtracting the path-count at $v$ from the path-count at $q$. If this count is greater than zero, we immediately identify that $w'(q) > \tau$. Otherwise, we perform the subtractions using the capped root-to-node sums as defined in \Cref{eq: sums}. Since all remaining weights sum to at most $m \cdot \tau$, the computed value is exact. If this resulting value is still higher than $\tau$, we report it as exceeding the threshold.

\paragraph{Tree decoration.}
This step of the algorithm decorates the internal nodes of the tree, to indicate the contribution of each $p \in S$ into the sum of the subtree of each node in the path toward the root.

Every node $v$ of the tree sets its contribution values $c^\odot(v)$ and $c^*(v)$ to $0$. For each $p \in S$ we use arrays $H_L$ and $H_L^*$ to find the highest nodes $v, v^*$ in $\lext(p)$ and $\lext^*(p)$, respectively. We set $c^\odot(v) \gets c^\odot(v) - w(p)$ and $c^*(v) \gets c^*(v) - w(p)$.

This step requires first calculating $H_L$ and $H_L^*$ as described in \Cref{subs: transition oracle}, and a constant-time operation per $p \in S$, resulting in $\Oh(m)$ time in total.

\paragraph{Bottom-up traversal.}
We describe the procedure for $\lchild^\odot(v)$. The procedures for the other two sums are analogous. 

The bottom-up traversal calculates the auxiliary sum of the weights in the subtree of each node $v$:
\[
    \summ^\odot(v) := \sum_{\substack{p: p \in R_v \\ v \in \lext(p)}} w(p)
\]
The sum is simply counted by taking the sum of the children sum-weights and adding $c^\odot(v)$.
Then in the traversal we check if the current node is a $\odot$-node, and if so, we set $\lchild^\odot(v) \gets \summ^\odot(\lchild(v))$, and $0$ otherwise.
The constant number of traversals takes $\Oh(m)$ time for this step of the procedure.

\paragraph{Top-down traversal.}
The prefix sum from the root is set up by the traversal, setting $\lsum^\odot(r) \gets \lchild^\odot(r)$ for the root $r$. Each subsequent node $v$ in the traversal gets the score of its parent and adds $\lchild^\odot(v)$. The analogous procedure finds $\lsum^*(v)$ and $\rsum^*(v)$.

This step once again takes $\Oh(m)$ time.

\paragraph{Obtaining new weights.}
The last step of the procedure obtains new weight $w'(v)$ by subtracting the values calculated in the previous step, as in \Cref{eq: sums}.

The last step takes $\Oh(|T|)$ time, hence the total execution time of this procedure is $\Oh(m)$.

\subsection{Enumerating}

The goal of this section is to implement the following procedure.
\blackboxpaths*

The high-level structure of the algorithm is that we iterate over $i=1,\dots,n$ while maintaining a bitvector in which we store
positions $q$ such that there is a $q$-$t$ path, for some $t\in T$, labelled with $Q[(i+1) \dd n]$. Before proceeding to describing the
details of the algorithm, we explain how to maintain this bitvector in $\Oh(nm)$ total time.

We need the following tool, which follows by using the correspondence between the states of the position automaton and a subset
of states of the Thomson automaton, and then applying the method of Bille and Farach-Colton~\cite{BFC2008}.\footnote{Note that the time bound in the original paper has an additional $\Oh(m\log m)$ term in the time complexity. Using atomic heaps to represent dictionaries for micro TNFAs, this term is straightforward to improve to $\Oh(m)$. See also Bille and Thorup~\cite{BT2009}.}

\begin{lemma}
\label{lemma: bit transition function}
Given a regular expression $R$ of size $m$ and a parameter $k$, we can construct in $\Oh(m+2^{k})$ time and space a data structure supporting the following query: given a character $\alpha \in \Sigma$ and a set $S$ of states of the position automaton of $R$ represented as a bitvector of length $m$, return the set $\delta(S, \alpha)$ as a bitvector of length $m$ in $\Oh(1+\frac{m}{k})$ time.
\end{lemma}

We apply the above lemma with $k=\log n$, assuming that the length of the machine word is at least $\log n$.
Thus, the input bitvector (and similarly the output bitvector) is provided as $\lceil m/\log n \rceil \leq 1+m/\log n$ machine words.
The $p$-th entry of the bitvector corresponds to state $p$ of position automaton.
We comment that applying the method of Bille and Farach-Colton requires transforming the input bitvector so that
its $p$-th entry corresponds to state $p$ of Thomson's automaton (and then apply an inverse transformation on the output bitvector),
but this can be done in $\Oh(1+\frac{m}{k}) $ by numbering the states of position automaton in the same order as their corresponding states
in Thomson's automaton, and tabulating the necessary bitwise operation in $\Oh(2^{k})$ time and space.

By applying the position automaton and applying \Cref{lemma: bit transition function} for $i=n,n-1,\dots,1$ we can obtain
each bitvector in which we store the positions $q$ such that there is a $q$-$t$, for some $p\in T$, path labelled with $Q[i \dd n]$ in
$\Oh(1+m/\log n)$ time each. However, we need to obtain these bitvector for $i=1,\dots,n$, i.e., in the reverse order.
We use the following black-box tool to achieve this. This trick is standard, see~\cite{DBLP:journals/informs/BringmannDNS15,DBLP:journals/tcs/MatiasP07}.

\begin{lemma}
\label{lem:reverse}
Let $f$ be function that, after receiving a parameter $i\in [n]$ and a state consisting of $k$ bits, returns a state consisting of $k$ bits.
Then, assuming that calling $f(i,\cdot)$ takes $t(n)$ time using $\Oh(k)$ bits of working space, given an initial state $S_{n+1}$ we can compute the
sequence of states $S_{i}=f(i,S_{i+1})$, for $i=1,\dots,n$ in $\Oh(t(n)n\log n)$ total time and using $\Oh(k\log n)$ bits of working space.
\end{lemma}

\begin{proof}
We apply divide-and-conquer. First, we compute $S_{n/2}$ in $\Oh(t(n)n)$ time. Then, we recurse to compute
$S_{1},S_{2},\dots,S_{n/2}$. Then, we again recurse to compute $S_{n/2+1},S_{n/2+2},\dots,S_{n}$.
The depth of the recursion is $\Oh(\log n)$, so the space complexity is $\Oh(k\log n)$ bits. The total time is $\Oh(t(n)n\log n)$
by straightforward calculation.
\end{proof}

When $m\geq \log n$, we apply \Cref{lem:reverse} to maintain a bitvector storing the set $S_{i+1}$ of positions $q$ such that there is a $q$-$t$ path labelled with
$Q[(i+1) \dd n]$, for $i=1,\dots,n$. By applying \Cref{lemma: bit transition function} on the reverse of the position automaton
with $k=\log n$,  we can compute $S_{i}=f(i,S_{i+1})$ in $\Oh(1+m/\log n)=\Oh(m/\log n)$ time after $\Oh(m+n)$ time and space preprocessing,
making the overall time $\Oh(mn)$. 
When $m<\log n$, we apply \Cref{lemma: bit transition function} to compute $S_{i\log n}$, for $i=1,\dots,n/\log n$. Computing
$S_{i\log n}$ from $S_{(i+1)\log n}$ takes $\Oh(\log n+m)=\Oh(\log n)$ time and uses $\Oh(\log n)$ bits of working space.
Next, with $S_{(i+1)\log n}$ in hand we compute and store $S_{i\log n+j}$, for $j=\log n,\dots,1$, in $\Oh(\log n)$ total time
using $\Oh(\log n)$ bits working space and $\Oh(m\log n)$ bits of space for storing all the states.
This allows us to compute $S_{i\log n+j}$, for $j=1,\dots,\log n$, in $\Oh(m\log n)$ total time and $\Oh(m)$ bits of working space.
The total time is thus $\Oh(nm)$ as required while the working space is $\Oh(n+m)$.
Thus, we can now assume that, while considering $i=1,\dots,n$, we have access to a bitvector
in which we store the positions $q$ such that there is a $q$-$t$, for some $p\in T$, path labelled with $Q[i \dd n]$.
The total time to maintain the bitvector is $\Oh(nm)$, and the working space is $\Oh(n+m)$.

While considering $i=1,\dots,n$ we maintain, for every position $p\in S_{i}$,
a list of all $s$-$p$ paths. As such a list is kept only for $p\in S_{i}$ (so there exists at least one $p$-$t$ path, for some $t\in T$), the total
number of stored paths is at most $\tau$, and the total space required to store them is $\Oh(n\tau)$. Each path is stored in a
persistent structure that allows creating in constant time a new path obtained by appending a single position, i.e. a (persistent) stack.
We apply \Cref{lemma: transition function} on the position automaton in which we replace the label of each position $q$ not present in the bitvector
with a placeholder character. Then, after $\Oh(m)$ time and space preprocessing, given a position $p$ we can return the set
$\delta(p,Q[i]) \cap S_{i+1}$ in time proportional to the size of the intersection. For each position $q$ in the intersection,
and for every path stored for $p$, we obtain a new path by appending $q$. We store the new path in the list of $q$. We observe that,
as every considered path is eventually present in the obtained set of at most $\tau$ paths, the total time to obtain the lists is $\Oh(n\tau)=\Oh(nm)$.

\section{Analysis of Small-Space Algorithm}
\label{sec:small analysis}

Consider a recursive subproblem on an input string of length $\ell$ with a regular expression of size $m$. Let $\occ \geq 1$ denote the number of paths within this subproblem. We will show by induction on $\ell$ that the total time $T(\occ, \ell)$ spent enumerating these paths satisfies:
\[ T(\occ, \ell) \;\le\; 4 \cdot \occ \cdot \ell m. \]
To avoid clutter, this assumes that recomputing the middle layer and finding a unique path take $\ell m$ time.

Recall $\mathcal{M} = \{p_1, \dots, p_k\}$ is the set of states in the middle layer that lie on at least one path. For a given state $p_i$, let $\alpha_i$ denote the exact path count of the outer loop child, and let $\beta_i$ denote the exact path count of the inner loop child. The number of paths containing $p_i$ is $\occ_i = \alpha_i \cdot \beta_i$, and $\sum_{i=1}^k \occ_i = \occ$.
By the definition of the outer/inner loop assignment, $\alpha_i \le \beta_i$ whenever one count is $1$ and the other is $>1$. $\sum_{i=1}^k \occ_i = \occ$.

The middle layer computation takes $\Oh(\ell m)$ time. Since it needs to be invoked $k$ times, for every new active state, and then once more to verify that there are no more states, we can bound this by $2k\ell m$ overall.

By definition $\occ_i = \alpha_i\beta_i$. By $T_i$ we denote the time spent on $p_i$'s paths. The goal is to show that:
\[T(\occ, \ell) = 2k\ell m + \sum_{i=1}^{k}T_i \leq 4 \cdot \occ \cdot \ell m.\]
We analyse $T_i$ by considering three cases:

\paragraph{Case 1: $\alpha_i = 1$ and $\beta_i = 1$.}
In this case, exactly one path passes through $p_i$ ($\occ_i = 1$). The algorithm uses \Cref{lemma: parsing} on both halves. The total cost is:
\[T_i \;=\; \frac{\ell}{2}m + \frac{\ell}{2}m \;=\; \ell m.\]

\paragraph{Case 2: $\alpha_i = 1$ and $\beta_i > 1$.}
Here, the outer side contains a single unique path extracted via \Cref{lemma: parsing}, while the inner side is evaluated recursively. By the inductive hypothesis, the recursive inner call requires at most $T(\beta_i, \ell/2) \le 4\beta_i(\ell/2)m = 2\beta_i\ell m$ time. Combining this with the base case cost we get:
\[T_i \;\le\; \frac{\ell}{2}m + T\left(\beta_i, \frac{\ell}{2}\right) \leq \ell m \left(\frac{1}{2} + 2\beta_i\right).
\]
\paragraph{Case 3: $\alpha_i > 1$ and $\beta_i > 1$.}
In this case, both sides require recursion. The outer side initiates a single recursive call of size $\ell/2$, while the inner side is fully reconstructed and evaluated $\alpha_i$ times. Applying the inductive hypothesis to both sides, the cost is bounded by:
\begin{align*}
T_i &\;\le\; T\left(\alpha_i, \frac{\ell}{2}\right) + \alpha_i \cdot T\left(\beta_i, \frac{\ell}{2}\right) \\
&\;\le\; 4\alpha_i\left(\frac{\ell}{2}\right)m + \alpha_i \cdot 4\beta_i\left(\frac{\ell}{2}\right)m \\
&\;=\; \ell m \left(2\alpha_i + 2\alpha_i\beta_i\right).
\end{align*}

Let $\mathcal{M} = \mathcal{M}_1 \cup \mathcal{M}_2 \cup \mathcal{M}_3$ be the partition of the states into the corresponding cases. Summing the time of computation for the middle states gives us:
\begin{align*}
T(\occ, \ell) &= 2k\ell m + \sum_{i = 1}^k T_i \\
&\leq 2k\ell m + \sum_{i: p_i \in \mathcal{M}_1}\ell m + \sum_{i: p_i \in \mathcal{M}_2}\ell m\left(\frac{1}{2}+2\beta_i\right) + \sum_{i: p_i \in \mathcal{M}_3}\ell m\left(2\alpha_i+2\alpha_i\beta_i\right).
\end{align*}
Note that we can express the middle layer computation term as $2k\ell m = \sum_{i=1}^k 2\ell m$. Distributing this $2\ell m$ overhead into each summation term yields:
\begin{align*}
T(\occ, \ell) &\leq \sum_{i: p_i \in \mathcal{M}_1}\ell m(2 + 1) + \sum_{i: p_i \in \mathcal{M}_2}\ell m\left(2 + \frac{1}{2}+2\beta_i\right) + \sum_{i: p_i \in \mathcal{M}_3}\ell m\left(2 + 2\alpha_i+2\alpha_i\beta_i\right) \\
&= \ell m \left[ \sum_{i: p_i \in \mathcal{M}_1} 3 + \sum_{i: p_i \in \mathcal{M}_2} \left(\frac{5}{2}+2\beta_i\right) + \sum_{i: p_i \in \mathcal{M}_3} \left(2 + 2\alpha_i+2\alpha_i\beta_i\right) \right].
\end{align*}
Each term can be bounded with $4\occ_i = 4\alpha_i\beta_i$:
\begin{enumerate}
    \item For $p_i \in \mathcal{M}_1$: Since $\alpha_i = 1$ and $\beta_i = 1$, we have $\occ_i = 1$. The bound holds trivially: $3 \leq 4 \cdot 1 = 4\occ_i$.
    \item For $p_i \in \mathcal{M}_2$: Since $\alpha_i = 1$ and $\beta_i \ge 2$, we have $\occ_i = \beta_i$. We require $\frac{5}{2} + 2\beta_i \le 4\beta_i \iff \frac{5}{2} \le 2\beta_i$, which holds since $2\beta_i \ge 4$.
    \item For $p_i \in \mathcal{M}_3$: Since $\alpha_i \ge 2$ and $\beta_i \ge 2$, we have $\occ_i = \alpha_i\beta_i$. We require $2 + 2\alpha_i + 2\alpha_i\beta_i \le 4\alpha_i\beta_i \iff 2\le  2\alpha_i\beta_i - 2\alpha_i \iff 1 \leq \alpha_i(\beta_i - 1)$, which holds for $\beta_i \geq 2$.
\end{enumerate}
Substituting these upper bounds back into our equation completes the inductive step:
\[ T(\occ, \ell) \;\le\; \ell m \sum_{i=1}^k 4\occ_i \;=\; 4 \cdot \occ \cdot \ell m. \]

\section{Analysis of Trade-off Algorithm}
\label{sec:tradeoff analysis}

Consider a recursive subproblem of enumeration with a string of length $\ell$ that admits $\occ$ paths, regular expression of size $m$, and threshold $\tau$. We will show that the total time of outputting these paths $T(\occ, \ell)$ satisfies:
\[T(\occ, \ell) \leq \ell m\left(c\frac{\occ}{\tau} + d\right) + \ell\cdot \occ,\]
for some constants $c,d>0$ to be defined later.

Let $\mathcal{M}$ denote the states on the middle layer. Let $G_1, \dots, G_k$ be the groups generated by the greedy algorithm. Greedy grouping ensures that each group contains at least $\tau$ paths unless the subsequent state is heavy. The only exception is a group of light states that is ended by the next heavy state; such a group may be arbitrarily small because the subsequent heavy state interrupts extending the group. However, every such group, except possibly the final group $G_k$, is followed by a heavy state that has at least $\tau$ paths by definition. Since there are at most $\frac{\occ}{\tau}$ heavy groups, there can be at most $\frac{\occ}{\tau} + 1$ small groups. Therefore
\[k \le 2\frac{\occ}{\tau} + 1.\]

The middle layer is recomputed at most $k+1$ times: once per group and one final time to confirm that no states remain. Each recomputation takes $\ell m$ time, so the total is at most $(k+1)\ell m$.

For each group $G_i$ we require that its cost is upper bounded as $T_i(\occ_i, \ell) \leq \frac{\ell m}{2}\left(\frac{3}{2}c\frac{\occ_i}{\tau} + d\right) + \occ_i\ell$,
where $\occ_{i}$ denotes the number of paths in the group.
Each group has its associated left and right path counts. For a heavy group these are just the counts from \Cref{lemma: path counting}, and for a group of multiple light states, these are the sums of individual counts. We denote by $\alpha_i$ the exact path count of the outer loop and $\beta_i$, the exact inner count. To analyse the time $T_i(\occ_i, \ell)$ of outputting paths of $G_i$, we consider two cases: a group of light states and a single heavy state.

\paragraph{Case 1: group of light states.}
For a group of light states we run the enumeration procedure twice to obtain lists of paths on both sides. The time of those two calls is
\[\frac{\ell}{2}m + \frac{\ell}{2}m = \ell m,\]
and the cost of constructing the $\occ_i$ paths is 
\[\occ_i \cdot \ell.\]
The total cost of this case is thus 
\[\ell m + \occ_i\ell.\]

We require
\begin{align*}
T_i(\occ_i, \ell) = \ell m + \occ_i\ell &\leq \frac{\ell m}{2}(\frac{3}{2}c\frac{\occ_i}{\tau} + d) + \occ_i\ell\\
\end{align*}
which holds for any $d \geq 2$.

\paragraph{Case 2: group with a single heavy state.}
For a heavy state with path counts $\alpha_i$ and $\beta_i$ such that $\tau < \beta_{i}$, we recurse on both sides. By the inductive hypothesis:
\begin{align*}
T_i(\occ_i, \ell) &\leq T(\alpha_i, \ell/2) + \alpha_i \cdot T(\beta_i, \ell/2) \\
&\leq \frac{\ell}{2}m  \left( c\frac{\alpha_i} {\tau} + d \right) + \frac{\ell}{2}\alpha_i + \alpha_i \cdot \frac{\ell}{2}m \left( c\frac{\beta_i}{\tau} + d \right) + \frac{\ell}{2}\alpha_i\beta_i \\
&\leq \frac{\ell m}{2} \left( c\frac{\alpha_{i}}{\tau} +d + c\frac{\occ_{i}}{\tau} + \alpha_{i}d\right) + \occ_{i} \ell \\
& = \frac{\ell m}{2} \left( c\left(\frac{\alpha_{i}}{\tau} + \frac{\occ_{i}}{\tau}\right) +d(1+\alpha_{i})\right) + \occ_{i} \ell 
\end{align*}
Since $\alpha_i\beta_i=\occ_i$ and $\beta_i > \tau$ we get $\alpha_i \leq \frac{\occ_i}{\tau+1}$. 
Plugging this in the above expression and adding an assumption $c\geq 4d$ yields:
\begin{align*}
T_i(\occ_i, \ell) &\leq \frac{\ell m}{2} \left( c\left(\frac{\occ_i}{\tau(\tau+1)} + \frac{\occ_{i}}{\tau} + \frac{1}{4}\frac{\occ_i}{\tau+1}\right)+d \right) + \occ_i\ell \\
& \leq \frac{\ell m}{2} \left( c\frac{5/4\tau+2}{\tau(\tau+1)}\occ_{i}+d \right) + \occ_i\ell
\end{align*}
We require:
\begin{align*}
T_i(\occ_i, \ell) &\leq \frac{\ell m}{2}(\frac{3}{2}c\frac{\occ_i}{\tau} + d) + \occ_i\ell \\
\frac{\ell m}{2} \left( c\frac{5/4\tau+2}{\tau(\tau+1)}\occ_{i}+d \right) + \occ_i\ell &\leq \frac{\ell m}{2}(\frac{3}{2}c\frac{\occ_i}{\tau} + d) + \occ_i\ell \\
\frac{\ell m}{2} \left( c\frac{5/4\tau+2}{\tau(\tau+1)}\occ_{i} \right)  &\leq \frac{3}{4}\ell m c\frac{\occ_i}{\tau} \\
2(5/4\tau+2)  &\leq 3(\tau+1) \\
2 & \leq \tau 
\end{align*}
which holds as otherwise we would be running the small-space version of the algorithm.

Finally we get:
\begin{align*}
T(\occ, \ell) &\leq (k+1)\ell m + \sum_{i = 1 }^k T_i(\occ_i, \ell) \\
& \leq (k+1)\ell m + \sum_{i=1}^k \left(\frac{\ell m}{2}\left(\frac{3}{2}c\frac{\occ_i}{\tau} + d\right) + \occ_i\ell\right) \\
& = (k+1)\ell m + k \frac{\ell m}{2} d + \frac{\ell m}{2} \frac{3}{2}c \frac{\occ}{\tau} + \occ\ell \\
& = \ell m \left( k(1+d/2)+1  +\frac{3}{4} c\frac{\occ}{\tau} \right) + \occ\ell \\
& \leq \ell m \left( (2\frac{\occ}{\tau}+1)(1+d/2)+1  +\frac{3}{4} c\frac{\occ}{\tau} \right) + \occ\ell
\end{align*}
We require:
\begin{align*}
\ell m \left( (2\frac{\occ}{\tau}+1)(1+d/2)+1  +\frac{3}{4} c\frac{\occ}{\tau} \right) + \occ\ell &\leq \ell m (c\frac{\occ}{\tau}+d) + \occ\ell \\
(2\frac{\occ}{\tau}+1)(1+d/2)+1 &\leq \frac{1}{4} c \frac{\occ}{\tau} + d \\
2 - d/2 & \leq \frac{\occ}{\tau}(c/4 - 2 - d)
\end{align*}
which holds for $d\geq 4$ and $c \geq 4(2+d)$.

\section{Analysis of Amortised Algorithm}
\label{sec:amortised analysis}

We first argue that the delay between reporting two paths by the modified algorithm is $\Oh(nm)$. Recall that
after the modification when reporting the first path in the group we recurse only on the larger side. Thus, the time to report
the first path, for a string of length $n$ and regular expression of size $m$, is $\Oh(nm)$ plus the time to report
the first path, for a string of length $n/2$ and the same regular expression. This solves to $\Oh(nm)$.
This allows us to analyse the delay between reporting two paths, for a string of length $n$ and regular expression of size $m$
as follows. If we move to the subsequent group to report the next path, then the delay can be bounded by $\Oh(nm)$
using the same argument as when analysing the time to report the first path. Otherwise, either we keep the same path on the smaller
side and the delay is bounded by the delay on the larger side, or we move to the next path on the smaller side and take
the first path on the larger side. In either case, we recurse only on one side and possibly pay the extra $\Oh(nm)$, making
the overall delay $\Oh(nm)$.

To analyse the time complexity of the obtained algorithm, we think that it
terminates after outputting the $\occ'$-th path, and analyse its total time complexity. In reality, the algorithm does not terminate,
so this is just a conceptual trick for the purpose of analysing the complexity.

We proceed by induction on $\ell$. Consider a recursive subproblem of enumeration with a string of length $\ell$ that admits $\occ$ paths, regular expression of size $m$, and threshold $\tau$.
We show the total time of outputting these paths $T(\occ, \ell)$ satisfies:
\[T(\occ', \ell) \leq \ell m\left(c\frac{\occ'}{\tau} + d\right) + \ell\cdot \occ'.\]

Let $\mathcal{M}$ denote the states on the middle layer. Let $G_1, \dots, G_k$ be the groups generated by the greedy algorithm
and then considered while enumerating the first $\occ'$ paths.
Arguing as in the previous section, we have
\[k \le 2\frac{\occ'}{\tau} + 1.\]
The total time for recomputing the middle layer is at most $(k+1)\ell m$.

For every $i=1,\dots,k-1$, by the analysis from the previous section the cost of group $G_{i}$ is upper bounded as
$T_i(\occ_i, \ell) \leq \frac{\ell m}{2}\left(\frac{3}{2}c\frac{\occ_i}{\tau} + d\right) + \occ_i\ell$,
where $\occ_{i}$ denotes the number of paths in the group. 
Let $\occ'' = \occ' - \sum_{i=1}^{k-1} \occ_{i}$.

For the last group $G_{k}$, we have two cases. If it is a group of light states then its cost is $\ell m + \occ'' \ell$,
and we have $T_k(\occ'', \ell) \leq \frac{\ell m}{2}\left(\frac{3}{2}c\frac{\occ''}{\tau} + d\right) + \occ''\ell$ by the calculation
from the previous section.
Otherwise, it is a heavy state with path counts $\alpha_{k}$ and $\beta_{k}$.
We recurse to output the first $\alpha'_{k} = \lceil \occ'' / \beta_{k} \rceil$ paths from the left side.
For $\alpha'_{k}=1$, this is done directly by invoking \Cref{lemma: parsing}, and otherwise we recurse.
To ensure that the paths are generated in the same order, irrespectively of the value of $\occ'$, we actually always 
first invoke \Cref{lemma: parsing}, store its result, and use it as the first path from the left side. Then, if $\alpha'_{k} > 1$,
we recurse on the left side, but to avoid reporting the same path twice we always compare the next path with the stored result,
and ignore it if necessary.
For $j=1,\dots,\alpha'_{k}-1$, we recurse
to output all $\beta_{k}$ paths from the right side. Finally, for $j=\lceil \occ'' / \beta_{k} \rceil$, we recurse
to output the first $\beta_{k}' = \occ'' - (\lceil \occ'' / \beta_{k} \rceil-1) \beta_{k}$ paths from the right side.

For $\alpha'_{k}=1$, the total time becomes:
\begin{align*}
T_k(\occ'', \ell) &\leq T(\occ'', \ell/2)  \\
& \leq \frac{\ell m}{2}\left(c\frac{\occ''}{\tau} + d\right) + \occ''\ell \\
& \leq \frac{\ell m}{2}\left(\frac{3}{2}c\frac{\occ''}{\tau} + d\right) + \occ''\ell 
\end{align*}
while for $\alpha'_{k}>1$ it is:
\begin{align*}
T_k(\occ'', \ell) &\leq T(\alpha'_k, \ell/2) + (\alpha'_k-1) \cdot T(\beta_k, \ell/2) + T(\beta'_{k}, \ell/2) \\
& \leq \frac{\ell m}{2} \left( c\left(\frac{\alpha'_{k}}{\tau} + (\alpha'_{k}-1)\frac{\beta_{k}}{\tau}+\frac{\beta'_{k}}{\tau}\right) +d(1+(\alpha'_{k}-1)+1)\right) + \occ'' \ell \\
& \leq \frac{\ell m}{2} \left( c\left(\frac{\alpha'_{k}}{\tau} +\frac{\occ''}{\tau} \right) +d(1+\alpha'_{k})\right) + \occ'' \ell 
\end{align*}
using $\alpha'_{k} \leq \frac{\occ''}{\tau}+1$ and $\alpha'_{k} > 1$ we obtain $\alpha'_{k} \leq 2\frac{\occ''}{\tau}$.
Adding a stronger assumption $c \geq 8d$ and proceeding as in the previous section allows us to obtain the following upper bound:
\begin{align*}
T_k(\occ'', \ell) & \leq \frac{\ell m}{2} \left( c\left(\frac{\alpha'_{k}}{\tau} +\frac{\occ''}{\tau} \right) +d(1+\alpha'_{k})\right) + \occ'' \ell \\
& \leq \frac{\ell m}{2}\left(\frac{3}{2}c\frac{\occ''}{\tau} + d\right) + \occ''\ell + \frac{\ell m}{2}\frac{c}{\tau} \\
& \leq \frac{\ell m}{2}\left(\frac{3}{2}c\frac{\occ''}{\tau} + d\right) + \occ''\ell + \frac{c \ell m}{2\tau} \\
\end{align*}

Summing over all the groups, we get:
\begin{align*}
T(\occ', \ell) &\leq (k+1)\ell m + \sum_{i=1}^{k-1} T_i(\occ_i, \ell)  + T_{k}(\occ'', \ell) \\
& \leq \ell m \left( (2\frac{\occ'}{\tau}+1)(1+d/2)+1  +\frac{3}{4} c\frac{\occ'}{\tau} +\frac{c}{2\tau} \right) + \occ'\ell
\end{align*}
We require:
\begin{align*}
\ell m \left( (2\frac{\occ'}{\tau}+1)(1+d/2)+1  +\frac{3}{4} c\frac{\occ'}{\tau} + \frac{c}{2\tau} \right) + \occ'\ell &\leq \ell m (c\frac{\occ'}{\tau}+d) + \occ'\ell \\
(2\frac{\occ'}{\tau}+1)(1+d/2)+\frac{c}{2\tau} &\leq \frac{1}{4} c \frac{\occ'}{\tau} + d \\
2-\frac{d}{2}+\frac{c}{2\tau} & \leq \frac{\occ'}{\tau}(c/4 - 2 - d)
\end{align*}
which holds for $d\geq 4$, $c = 8d$, and sufficiently large $\occ' \geq 8$. 
We note that the time to report the next solution is always $\Oh(\ell m)$, so the first
$\occ'$ solutions are reported in $\Oh(\occ' \cdot \ell m)$ time. By choosing $d$ large enough, we can absorb this in our inductive assumption for any fixed constant $\occ'$.

\end{document}